%% file: main.tex
\documentclass[a4paper,fleqn]{cas-dc}
\usepackage[authoryear]{natbib}
\usepackage{algorithmic}
\usepackage{algorithm}
\usepackage[caption=false,font=normalsize,labelfont=sf,textfont=sf]{subfig}
\usepackage{textcomp}
\usepackage{url}
\usepackage{verbatim}
\usepackage{color,soul}
\usepackage{cleveref}
\ExplSyntaxOn
\cs_gset:Npn \__first_footerline: { \group_begin: \small \rmfamily \bfseries \itshape Preprint~submitted~to~a~journal \group_end: }
\RenewDocumentCommand \printorcid { } { \seq_if_empty:NF \g_stm_orcid_seq { \group_begin: \tex_let:D \thefootnote \relax \footnotetext { \raggedright \textsc{orcid}(s):\c_space_token \seq_use:Nn \g_stm_orcid_seq { ;~ } } \group_end: } }
\ExplSyntaxOff

\begin{document}
\let\WriteBookmarks\relax
\def\floatpagepagefraction{1}
\def\textpagefraction{.001}

\shorttitle{}
\shortauthors{S. Bhujel et al.}

\title[mode=title]{Trajectory-Adaptive UAV GPS Spoofing Detection via Unsupervised Domain Adaptation with a Learnable Alignment Matrix}

\author[1]{Sajan Bhujel}
\author[2]{Fuhao Li}
\author[3]{Jielun Zhang}
\author[1]{Musabbir Al Momit}
\author[4]{Yutian Pang}
\author[1]{Jueming Hu}
\cormark[1]
\ead{jueming@ou.edu}

\affiliation[1]{organization={School of Aerospace and Mechanical Engineering, University of Oklahoma},
            city={Norman},
            state={OK},
            postcode={73019-1052},
            country={USA}}
\affiliation[2]{organization={Department of Computer Science, La Sierra University},
            city={Riverside},
            state={CA},
            postcode={92505},
            country={USA}}
\affiliation[3]{organization={School of Electrical Engineering and Computer Science, University of North Dakota},
            city={Grand Forks},
            state={ND},
            postcode={58202},
            country={USA}}
\affiliation[4]{organization={Department of Aerospace Engineering and Engineering Mechanics, The University of Texas at Austin},
            city={Austin},
            state={TX},
            postcode={78712},
            country={USA}}

\cortext[1]{Corresponding author}

\begin{abstract}
Uncrewed Aerial Vehicles (UAVs) rely heavily on Global Positioning System (GPS) measurements for safe navigation, making them vulnerable to spoofing attacks. Most existing spoofing detectors are trained for specific flight tasks and may degrade on trajectories with different flight dynamics due to trajectory-induced domain shift.
To address this limitation, this paper proposes TA-UAV, a deep learning-based trajectory-adaptive GPS spoofing detector that formulates cross-trajectory spoofing detection as an unsupervised Domain Adaptation (DA) problem.
TA-UAV integrates a Gated Recurrent Unit (GRU) feature extractor and Domain-Adversarial Neural Network (DANN) objectives to facilitate knowledge transfer from labeled source-domain trajectories to unlabeled target-domain trajectories.
In addition, TA-UAV introduces a learnable alignment matrix that rotates, rescales, and mixes the coordinates of each target-domain GPS window to facilitate domain alignment. TA-UAV is evaluated under random, replay, and stealth attacks and achieves the highest F1-score across all source–target trajectory-domain pairs under each attack. Compared with DANN alone, it improves the F1-score by 7.4, 33.6, and 20.9 percentage points. TA-UAV also maintains high F1-scores under persistent attacks and is further evaluated across different training and testing attack rates. Moreover, it reduces the average source–target Wasserstein distance by approximately 64.6\% compared with the source-only GRU. Our results further show that the TA-UAV framework can be readily extended to other DA methods, such as Correlation Alignment (CORAL), Maximum Mean Discrepancy (MMD), and Joint Adaptation Network (JAN), improving their F1-scores under all three attacks.
\end{abstract}


\maketitle

\section{Introduction}

\begin{figure}[pos=t]
    \centering
    \includegraphics[width=0.7\linewidth]{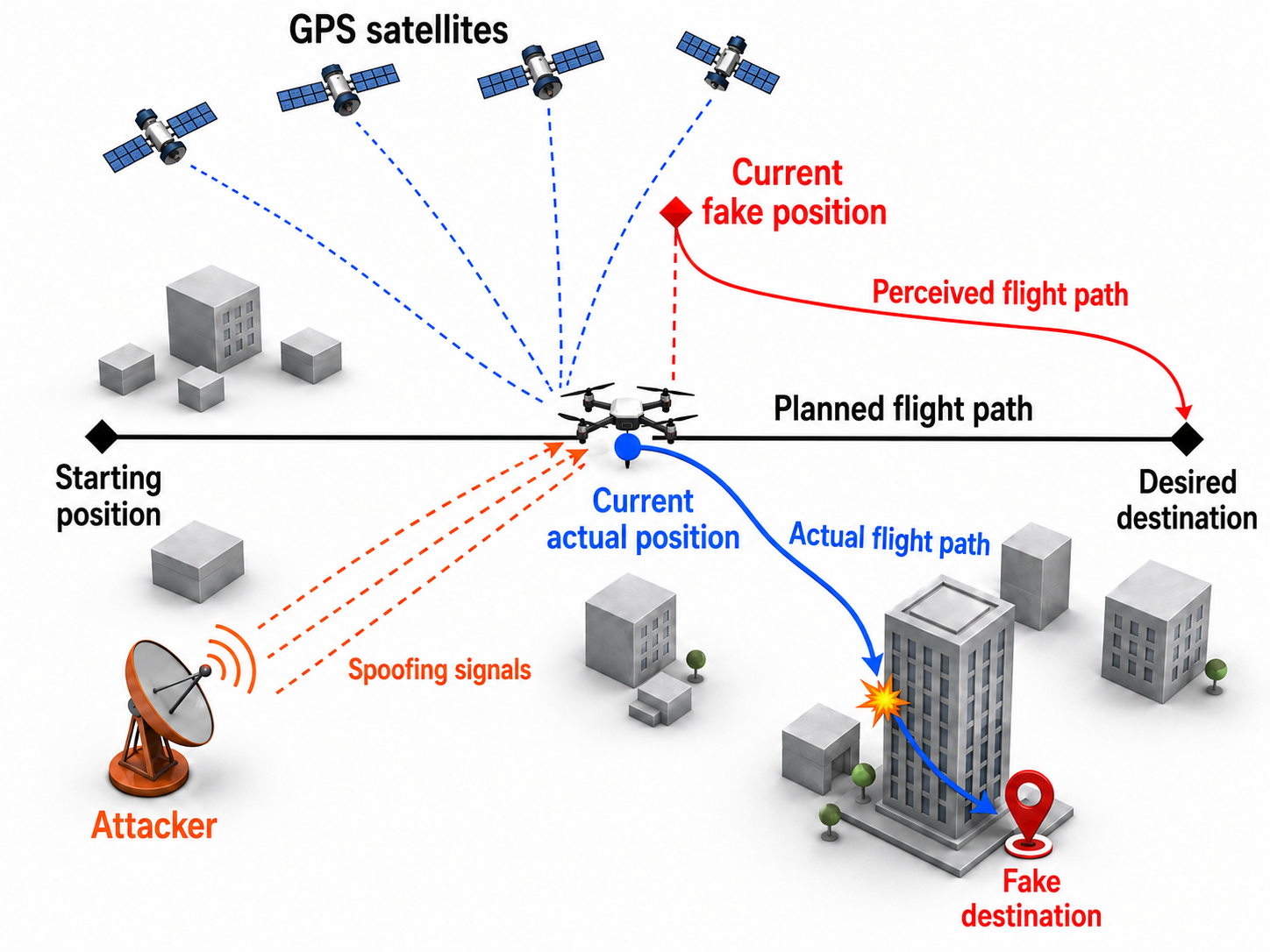}
    \caption{Illustration of a UAV GPS spoofing attack causing deviation from the planned flight trajectory through counterfeit GPS signals.}
    \label{fig:gps_spoofing_scenario}
\end{figure}

Global Positioning System (GPS) has become a critical positioning, navigation, and timing infrastructure for modern autonomous and connected systems, including ground vehicles, aircraft, maritime platforms, and Uncrewed Aerial Vehicles (UAVs) \citep{ahmed2025evolution, jiang2026uav}. The global installed base of Global Navigation Satellite System (GNSS)-enabled devices is projected to reach nearly 9 billion units by 2033, reflecting the widespread dependence of modern society on satellite navigation services \citep{euspa2024market}. The economic and operational importance of GPS is substantial, with a major GPS service disruption estimated to cause economic losses of approximately \$1 billion per day in the United States alone \citep{oconnor2019gps}. However, civilian GPS signals are openly accessible and transmitted at very low power levels, making them vulnerable to intentional interference, jamming, and spoofing attacks \citep{ranyal2021unmanned}. As illustrated in \Cref{fig:gps_spoofing_scenario}, UAVs that rely on GPS for localization, trajectory tracking, and autonomous navigation can be misled by spoofed GPS signals, resulting in mission deviation, unsafe maneuvers, or obstacle collision. Reliable GPS spoofing detection is therefore essential for safe UAV operation.

Traditional GPS spoofing detection methods mainly rely on cryptographic authentication, receiver-level signal analysis, or consistency checking between GPS measurements and auxiliary UAV information such as inertial, visual, or motion-based measurements \citep{pozzobon2010anti,montgomery2009receiver,varshosaz2019spoofing,jansen2018crowd}. Although effective under specific operational conditions, these methods often require cryptographic support, access to low-level GPS receiver features, hardware modification, or additional sensors, which may be impractical for lightweight UAV platforms \citep{wesson2012practical,khoei2022comparative}. As an alternative, Machine Learning (ML) and Deep Learning (DL)-based detectors have gained increasing attention because they can learn spoofing-induced trajectory anomalies  from navigation measurements without requiring hardware modification \citep{hu2025reinforcement,wei2022perdet,xue2020deepsim}.

Despite their promising performance, most existing DL-based GPS spoofing detectors are developed under the conventional supervised learning assumption that the training and testing data are independent and identically distributed (i.i.d.) \citep{radovs2024recent, sung2022gps, jafarnia2012gps}. This assumption is often violated in real UAV deployment, where flight trajectories can vary significantly due to mission objectives, maneuvering behaviors, obstacle interactions, and operating environments \citep{shukla2024trajectory}. Consequently, a detector trained on one trajectory distribution may experience substantial performance degradation when deployed on another related but statistically different trajectory distribution. This cross-trajectory distribution discrepancy, commonly referred to as domain shift, is particularly important for UAV GPS spoofing detection because different flight paths can produce different GPS trajectory patterns and latent temporal representations, even under the same spoofing attack type \citep{zhou2022domain, collegio2026uav}. However, prior studies have primarily evaluated spoofing detectors under fixed or closely matched training and testing conditions, leaving cross-trajectory generalization largely unexplored \citep{sung2022gps, aissou2021tree, khoei2023supervised, semanjski2019use}. Since collecting and labeling spoofing data for every possible flight path, mission condition, and operating environment is unrealistic, there is a need for a detection framework that can adapt from labeled source-domain trajectories to unlabeled target-domain trajectories under trajectory-induced domain shift.

Domain Adaptation (DA), a special form of transfer learning, provides a principled approach for addressing domain shift by transferring knowledge from a labeled source domain to a related target domain \citep{kouw2018introduction, zhang2022transfer,li2025catch}. DA methods reduce source-target distribution discrepancy by learning domain-invariant feature representations while preserving task-discriminative information. For UAV GPS spoofing detection, DA enables a model to use labeled source trajectories and unlabeled target trajectories to learn features that improve spoofing detection on target flight paths whose spoofing labels are unavailable \citep{he2025unsupervised}.

To the best of our knowledge, this is the first work to investigate unsupervised DA for UAV GPS spoofing detection under trajectory-induced domain shift, without requiring labeled target-domain spoofing data. To address this problem, we propose TA-UAV, a trajectory-adaptive UAV GPS spoofing detection framework. TA-UAV learns spoofing-discriminative temporal features from labeled source-domain GPS trajectory windows and uses unlabeled target-domain windows to reduce the source-target distribution discrepancy. To generate obstacle-aware flight trajectories, a Deep Q-Network (DQN)-based path planner is trained under nominal GPS conditions, and three trajectory domains are constructed in which the UAV starts from the $X$, $Y$, or $Z$ edge of the flight space with a different horizontal speed. TA-UAV integrates a Gated Recurrent Unit (GRU)-based temporal encoder to extract latent representations from raw GPS position sequences and adopts Domain-Adversarial Neural Network (DANN)-based alignment with an annealed adaptation weight to learn features that are both spoofing-discriminative and less sensitive to trajectory-induced domain shifts.  TA-UAV further introduces a learnable alignment matrix that transforms the target-domain GPS windows before the shared encoder. This matrix is learned without target labels, using the reversed domain-adversarial gradient, and adds only nine parameters to the detector. The main contributions of this work are summarized as follows.

\begin{enumerate}
\item We formulate UAV GPS spoofing detection under trajectory-induced domain shift as an unsupervised DA problem and develop TA-UAV, a trajectory-adaptive detection framework that enables spoofing detection on a new trajectory domain using only unlabeled target-domain data.

\item We introduce a learnable alignment matrix that is applied to the target-domain input windows and trained jointly with DANN through the domain-adversarial loss. The matrix applies a learnable linear transformation to each normalized GPS position, allowing rotation, rescaling, and mixing of the coordinates to account for differences in flight direction and motion scale between the trajectory domains. This input-level transformation complements the feature-level adversarial alignment of DANN.

\item Extensive experiments across six source--target trajectory-domain pairs evaluate TA-UAV separately against random, replay, and stealth attacks. TA-UAV achieves the highest F1-score in all 18 pair--attack combinations and consistently outperforms the source-only GRU, Long Short-Term Memory (LSTM), and one-dimensional Convolutional Neural Network (1D-CNN) baselines and DANN without the alignment matrix. TA-UAV also maintains high F1-scores under persistent attacks and is further evaluated across different training and testing attack rates.

\item We demonstrate that TA-UAV reduces the source--target distribution mismatch in the learned feature space using t-distributed Stochastic Neighbor Embedding (t-SNE) visualizations and Wasserstein-distance measurements. We further extend the TA-UAV framework to Correlation Alignment (CORAL), Maximum Mean Discrepancy (MMD), and Joint Adaptation Network (JAN), improving their F1-scores under all three attacks.
\end{enumerate}

The remainder of this article is organized as follows. \Cref{sec:literature_review} reviews related work on UAV GPS spoofing detection, sequential learning for UAV trajectories, and DA for time-series data. \Cref{sec:methodology} formulates the problem and presents the proposed TA-UAV framework. \Cref{sec:experimental_setup} describes the generation of the UAV trajectory dataset and the construction of the trajectory domains. \Cref{sec:experimental_results} presents the case studies, including the inference latency of TA-UAV and its detection performance under random, replay, and stealth attacks. \Cref{sec:discussion} examines the feature-level alignment, the detection performance of TA-UAV under persistent attacks, and its compatibility with other DA methods. Finally, \Cref{sec:conclusion} concludes the article.

\section{Literature Review}
\label{sec:literature_review}
 This section first discusses UAV GPS spoofing detection methods, ranging from signal-level and hardware-assisted countermeasures to data-driven detectors, and highlights their reliance on fixed single-domain assumptions in \Cref{subsec:UAV_GPS_Spoofing_Detection}. We then review sequential learning models that exploit the temporal structure of UAV trajectories for anomaly and spoofing detection in \Cref{subsec:Sequential_Learning}. Finally, we examine DA techniques for time-series and Cyber-Physical Systems (CPS) in \Cref{subsec:DA_for_time_series}, which provide the methodological foundation for addressing the trajectory-induced distribution shift.

\subsection{UAV GPS Spoofing Detection}
\label{subsec:UAV_GPS_Spoofing_Detection}

As autonomous UAVs increasingly depend on GPS for positioning, path planning, and mission execution, GPS spoofing attacks, which broadcast counterfeit GNSS signals to induce false position estimates, have emerged as a critical threat to flight safety and operational integrity \citep{kerns2014unmanned,tippenhauer2011requirements,jafarnia2012gps,ranganathan2016spree,shafiee2018detection,wei2022perdet, hu2025reinforcement}.
Extensive research has been conducted to develop detection mechanisms spanning signal-level countermeasures, hardware-assisted approaches, and data-driven methods.
For instance, \citet{kerns2014unmanned} demonstrated a real-world GPS spoofing attack against a civilian UAV, showing that an adversary can gradually seize full navigational control without triggering any onboard alert, which exposed the fundamental lack of signal integrity verification in commercial autopilot systems. \citet{tippenhauer2011requirements} analyzed the physical and geometric requirements for a successful civilian GPS spoofing attack, establishing a formal attacker model and deriving the conditions under which a spoofer can seamlessly take over a victim receiver, with results showing that even low-cost hardware is sufficient to mount effective attacks in open-sky environments.
\citet{jafarnia2012gps} provided a comprehensive survey of GPS vulnerability to spoofing threats and reviewed antispoofing techniques, including multi-antenna processing and signal quality monitoring, identifying the practical constraints that limit the deployment of each approach on commercial receivers.
To address hardware dependency, \citet{ranganathan2016spree} proposed SPREE, a software-only spoofing-resistant receiver that tracks auxiliary satellite peaks to expose counterfeit signals, achieving substantially higher detection accuracy than Receiver Autonomous Integrity Monitoring (RAIM)-based methods under realistic spoofing conditions.
\citet{shafiee2018detection} proposed a multi-layer neural network classifier trained on correlator output features from single-frequency GPS receivers, with results showing that the proposed approach achieves high detection accuracy across multiple spoofing scenarios while remaining compatible with unmodified commercial receiver hardware. \citet{wei2022perdet} proposed PerDet, a perception-data-driven UAV GPS spoofing detection framework that fuses accelerometer, gyroscope, magnetometer, barometer, and GPS readings as input features to an ML classifier, achieving a detection rate of 99.69\% and demonstrating that multi-sensor perception fusion provides a robust and hardware-independent detection strategy for UAV platforms.
However, all of these methods are designed and evaluated under fixed single-domain conditions, implicitly assuming that deployment environments match training conditions.
In practice, UAV flights performed for different missions exhibit significant distributional differences in their trajectories, causing detection performance to degrade substantially when models are transferred to new trajectory domains.

\subsection{Sequential Learning for UAV Trajectory Anomaly Detection}
\label{subsec:Sequential_Learning}

UAV trajectories are inherently sequential, comprising temporally ordered position, velocity, and attitude observations that encode both normal flight dynamics and spoofing-induced navigation deviations, making recurrent models a natural fit for detection tasks \citep{hochreiter1997long,cho2014learning,lu2024uav,tang2023gru}. For instance, \citet{hochreiter1997long} introduced LSTM, which resolves the vanishing gradient problem in standard Recurrent Neural Networks (RNNs) through dedicated gating mechanisms, enabling reliable modeling of long-range temporal dependencies in sequential sensor data.
\citet{cho2014learning} proposed GRU, which simplifies LSTM's gating structure into a unified update gate, achieving comparable modeling capacity with fewer parameters and lower computational overhead, making it well suited to resource-constrained UAV platforms.
For UAV-specific applications, \citet{lu2024uav} proposed MRA-LSTM, a multirate-aware LSTM for UAV flight data anomaly detection that explicitly models asynchronous multirate multivariate sensor streams through a multiscale update mechanism, with results on real UAV flight datasets showing superior anomaly detection performance over standard LSTM and GRU baselines.
\citet{tang2023gru} proposed a GRU and graph neural network-based interpretable anomaly detection framework for multivariate time series in Industrial Control Systems (ICS), which automatically learns inter-sensor dependencies and combines them with an attention mechanism to identify and localize anomalous behavior, achieving state-of-the-art detection accuracy on multiple ICS benchmarks.
However, existing sequential models assume that training and deployment data share the same statistical distribution.
When trajectory sequences are collected across different flight environments, the temporal feature representations learned by GRU and LSTM encoders become misaligned between domains, causing detection performance to degrade in unseen settings and motivating the need to align the source and target trajectory domains during training.

\subsection{Domain Adaptation for Time-Series and Cyber-Physical Systems}
\label{subsec:DA_for_time_series}

DA addresses the distributional mismatch between a labeled source domain and an unlabeled target domain, enabling knowledge transfer across heterogeneous environments, and has been widely studied in the context of CPS and time-series classification \citep{pan2010survey,ben2010theory,wang2018deep,wang2019adversarial,sun2016deep,ganin2016domain}. For instance, \citet{sun2016deep} proposed Deep CORAL, which minimizes domain shift by aligning the covariance matrices of source and target feature embeddings, achieving competitive cross-domain accuracy without requiring target labels and establishing second-order statistical alignment as an efficient adaptation baseline.
\citet{ganin2016domain} introduced DANN, which inserts a gradient reversal layer (GRL) between the feature extractor and a domain discriminator, compelling the encoder to produce domain-invariant representations through adversarial training, and has since been widely adopted across diverse transfer learning applications.
For CPS and sensor-based tasks, \citet{guo2019deep} proposed a Deep Convolutional Transfer Learning Network (DCTLN) for intelligent fault diagnosis of rotating machinery with unlabeled target-domain data, which combines a 1D-CNN for feature extraction with a DA module that minimizes distribution distance between source and target, achieving substantially improved cross-condition fault classification accuracy over non-adaptive baselines. \citet{cai2021time} addressed multivariate time-series DA via sparse associative structure alignment, enforcing both marginal and class-conditional feature consistency across domains and demonstrating consistent accuracy gains over non-adaptive baselines on sensor classification benchmarks.
However, these methods have not been applied to UAV GPS spoofing detection under trajectory-induced domain shift, where the source and target flight trajectories differ in flight dynamics, and they align only the learned feature representations without transforming the input trajectories.

To address the above limitations, this work develops TA-UAV, a trajectory-adaptive UAV GPS spoofing detection framework that integrates GRU-based temporal feature extraction with unsupervised DA. Unlike prior methods that assume matched training and testing distributions, TA-UAV mitigates trajectory-induced domain shift through DANN-based feature alignment and a learnable alignment matrix applied to the target-domain GPS windows, enabling spoofing detection on unlabeled target trajectories.

\section{Methodology}
\label{sec:methodology}

This section first formulates GPS spoofing detection under trajectory-induced domain shift as an unsupervised DA problem and then presents the proposed TA-UAV framework, including the GRU-based spoofing detector, the DANN-based DA module, and the learnable alignment matrix.
\subsection{Problem Formulation}

This work addresses adaptive UAV GPS spoofing detection under trajectory-induced domain shift. In practical UAV operations, the statistical characteristics of GPS trajectories can vary significantly with the UAV starting position, flight velocity, obstacle configuration, and resulting maneuvering behavior. For example, a UAV initialized from one spatial region and flying at a different velocity may follow a different path, execute different maneuvers, and interact with different obstacles compared with a UAV initialized from another region. In this setting, a spoofing detector trained on labeled data from one trajectory domain, referred to as the source domain, may suffer performance degradation when applied to another trajectory domain without spoofing labels, referred to as the target domain. The goal of this work is therefore to adapt a GPS spoofing detector trained using labeled source-domain data to an unlabeled target trajectory domain without requiring target-domain spoofing labels during training.

Let $\mathbf{p}_{t} = [x_{t},y_{t},z_{t}]^{\top}\in\mathbb{R}^{3}$ denote the UAV GPS position vector at time step $t$, with $x_{t}$, $y_{t}$, and $z_{t}$ representing the GPS coordinates along the three spatial axes. To determine whether the GPS measurement at time step $t$ is normal or spoofed, a temporal trajectory window of length $T$ is constructed using the current and previous GPS measurements, denoted as $X_t = \left[\mathbf{p}_{t-T+1}, \ldots, \mathbf{p}_{t-1}, \mathbf{p}_{t}\right]^{\top}\in \mathbb{R}^{T \times 3}$. The window label $Y_t\in\left\{0,1\right\}$ is assigned based on the final GPS measurement, where $0$ indicates normal and $1$ indicates spoofed. The source domain is constructed from labeled UAV GPS trajectory windows collected under source flight conditions, and is defined as $\mathcal{D}_s = \left(\mathcal{X}_s,\mathcal{Y}_s,P_s(X^s,Y^s)\right)$, where $\mathcal{X}_s\subset\mathbb{R}^{T\times 3}$ denotes the source-domain trajectory-window space, $\mathcal{Y}_s=\{0,1\}$ denotes the spoofing-label space, and $P_s(X^s,Y^s)$ denotes the joint distribution of source-domain trajectory windows and labels. Similarly, the target domain is defined as $\mathcal{D}_t = \left(\mathcal{X}_t,\mathcal{Y}_t,P_t(X^t,Y^t)\right)$, where $\mathcal{X}_t\subset\mathbb{R}^{T\times 3}$ denotes the target-domain trajectory-window space, $\mathcal{Y}_t=\{0,1\}$ denotes the spoofing-label space, and $P_t(X^t,Y^t)$ denotes the joint distribution of target-domain trajectory windows and labels. During unsupervised DA, labeled source-domain trajectory data $(\mathcal{X}_s,\mathcal{Y}_s)$ and only unlabeled target-domain trajectory data $\mathcal{X}_t$ are available during training. Since the source and target domains are generated under different flight conditions, their underlying data distributions are generally different:
\begin{equation}
P_s(X^s,Y^s) \neq P_t(X^t,Y^t).
\end{equation}
The objective is to learn a spoofing prediction function
$f_{\theta,\theta_y}: \mathcal{X}\rightarrow\{0,1\}$, where $\theta$ and
$\theta_y$ denote the feature extractor and spoofing classifier parameters,
respectively.

Ideally, the detector should minimize the classification risk on the target domain. However, because target-domain labels are unavailable during training, the target-domain risk cannot be minimized directly. Therefore, this work formulates GPS spoofing detection as an unsupervised DA problem, where the model is trained using labeled source-domain data and unlabeled target-domain data. Under the general unsupervised DA formulation, the detector is trained by minimizing the source-domain classification loss together with a DA loss that measures the discrepancy between the source and target feature distributions:
\begin{equation}
\label{eq:uda_problem}
\begin{aligned}
\min_{\theta,\theta_y}\;
&
\mathbb{E}_{(X^s,Y^s)\sim P_s}
\Big[
\ell\big(
g_{\theta_y}(\phi_{\theta}(\widetilde{X}^s)),Y^s
\big)
\Big]
\\
&
+
\lambda(p)\,
\mathcal{L}_{\mathrm{DA}}
\big(
\phi_{\theta}(\widetilde{X}^s),
\phi_{\theta}(\widetilde{X}^t)
\big),
\end{aligned}
\end{equation}
where $\phi_{\theta}(\cdot)$ denotes the GRU-based temporal feature extractor, $g_{\theta_y}(\cdot)$ denotes the spoofing classifier, $\ell(\cdot)$ is the binary classification loss, and $\widetilde{X}^s$ and $\widetilde{X}^t$ denote the normalized source and target windows. The DA loss $\mathcal{L}_{\mathrm{DA}}$ reduces the feature-distribution discrepancy between the source and target trajectory domains, and $\lambda(p)$ controls the contribution of domain alignment during training. 

\subsection{Proposed TA-UAV Framework}
\label{subsec:proposed_ta_uav}
TA-UAV consists of three components: a GRU-based spoofing detector that learns temporal features from GPS trajectory windows, a DANN-based DA module that aligns the source and target feature distributions, and a learnable alignment matrix that transforms the target-domain input windows before feature extraction.

\subsubsection{GRU-Based GPS Spoofing Detection}
\label{GRU}
GPS trajectory data are inherently sequential, since each position measurement is temporally correlated with previous UAV states. Therefore, effective spoofing detection requires a model capable of learning temporal motion patterns rather than treating each GPS point independently. RNNs are commonly used for sequential data modeling because they maintain hidden states that summarize information from previous time steps \citep{tsantekidis2022recurrent}. However, vanilla RNNs often suffer from difficulty in capturing long-term dependencies due to gradient vanishing and exploding issues. To address this limitation, gated recurrent architectures introduce control mechanisms that regulate the flow of historical information through time \citep{chung2015gated}.

In this work, we employ a GRU as the temporal feature extractor for GPS spoofing detection \citep{encalada2022early}. The GRU uses two gating mechanisms, namely the reset gate and the update gate, to selectively control the contribution of previous hidden states and newly observed inputs. This makes the GRU suitable for modeling UAV GPS trajectories, where spoofing attacks may introduce subtle temporal inconsistencies such as abnormal drift, replayed motion patterns, or sudden deviations from expected trajectory dynamics.

Each input sample is represented as a sliding window of GPS measurements. Let the input window at time step $t$ be denoted as
\begin{equation}
X_t =
\left[
\mathbf{p}_{t-T+1},
\mathbf{p}_{t-T+2},
\ldots,
\mathbf{p}_{t}
\right]^{\top}
\in \mathbb{R}^{T \times 3},
\end{equation}
where $\mathbf{p}_{t}=[x_{t},y_{t},z_{t}]^{\top}$ represents the GPS position vector at time step $t$, and $T$ is the window length. Before being passed to the GRU encoder, each input window is normalized coordinate-wise to reduce sensitivity to absolute trajectory location and scale. The normalized sequence is denoted as $\widetilde{X}_t=\{\widetilde{\mathbf{p}}_{\tau}\}_{\tau=t-T+1}^{t}$, where
\begin{equation}
\label{eq:window_norm}
\widetilde{\mathbf{p}}_{\tau}
=
\frac{\mathbf{p}_{\tau}-\boldsymbol{\mu}_t}{\boldsymbol{\sigma}_t},
\end{equation}
with $\boldsymbol{\mu}_t$ and $\boldsymbol{\sigma}_t$ denoting the coordinate-wise mean and standard deviation of the first $T-1$ positions $\{\mathbf{p}_{\tau}\}_{\tau=t-T+1}^{t-1}$ of the input window $X_t$, so that the current position $\mathbf{p}_t$ does not affect the normalization statistics. For numerical stability, any component of $\boldsymbol{\sigma}_t$ smaller than $10^{-6}$ is set to 1, so that a coordinate that remains constant over the first $T-1$ positions is only centered rather than divided by a value close to zero. Given the normalized GPS input vector $\widetilde{\mathbf{p}}_{\tau}$ at time step $\tau$ within the input window, the GRU updates its hidden state through reset and update gates. The reset gate $R_{\tau}$, update gate $Z_{\tau}$, candidate hidden state $\widetilde{H}_{\tau}$, and hidden state $H_{\tau}$ are computed as
\begin{equation}
\left\{
\begin{aligned}
R_{\tau} &= \sigma\left(W_{xr}\widetilde{\mathbf{p}}_{\tau} + W_{hr}H_{\tau-1} + b_r\right), \\
Z_{\tau} &= \sigma\left(W_{xz}\widetilde{\mathbf{p}}_{\tau} + W_{hz}H_{\tau-1} + b_z\right), \\
\widetilde{H}_{\tau}
&=
\tanh\left(
W_{xh}\widetilde{\mathbf{p}}_{\tau}
+
W_{hh}\left(R_{\tau} \odot H_{\tau-1}\right)
+
b_h
\right), \\
H_{\tau}
&=
(1-Z_{\tau})\odot H_{\tau-1}
+
Z_{\tau} \odot \widetilde{H}_{\tau}.
\end{aligned}
\right.
\end{equation}
Here, $\tau$ denotes the current time step within the input window, and $H_{\tau-1}$ denotes the hidden state from the previous time step. The matrices $W_{xr}$, $W_{xz}$, and $W_{xh}$ represent the input-to-hidden weights for the reset gate, update gate, and candidate hidden state, respectively. Similarly, $W_{hr}$, $W_{hz}$, and $W_{hh}$ represent the hidden-to-hidden weights. The terms $b_r$, $b_z$, and $b_h$ are bias vectors, $\sigma(\cdot)$ denotes the sigmoid activation function, $\tanh(\cdot)$ denotes the hyperbolic tangent activation function, and $\odot$ represents element-wise multiplication. The reset gate controls how much information from the previous hidden state is used to generate the candidate hidden state, while the update gate controls how the previous hidden state and the candidate hidden state are combined to form the current hidden state. Through this recursive mechanism, the GRU preserves useful temporal information from earlier GPS measurements while adapting to new motion patterns observed in the current window.

The proposed detector uses stacked GRU layers to transform the normalized GPS sequence into a compact latent representation. Let $N_g$ denote the number of GRU layers in the encoder. For the normalized input window $\widetilde{X}_t$, the hidden state of the first GRU layer is computed as
\begin{equation}
H_{\tau}^{(1)}
=
\mathrm{GRU}_1
\left(
\widetilde{\mathbf{p}}_{\tau},
H_{\tau-1}^{(1)}
\right),
\end{equation}
where $\widetilde{\mathbf{p}}_{\tau}$ is the normalized GPS position vector at time step $\tau$, and $H_{\tau-1}^{(1)}$ is the previous hidden state of the first GRU layer. For the remaining GRU layers, where $\ell=2,3,\ldots,N_g$, the hidden state is computed as
\begin{equation}
H_{\tau}^{(\ell)}
=
\mathrm{GRU}_{\ell}
\left(
H_{\tau}^{(\ell-1)},
H_{\tau-1}^{(\ell)}
\right),
\end{equation}
where $H_{\tau}^{(\ell-1)}$ is the output hidden representation from the previous GRU layer at the same time step, and $H_{\tau-1}^{(\ell)}$ is the previous hidden state of the $\ell$-th GRU layer. The final temporal feature representation is obtained from the last hidden state of the final GRU layer:
\begin{equation}
\label{feature_extractor}
\mathbf{z}_t
=
\phi_{\theta}(\widetilde{X}_t)
=
H_{t}^{(N_g)},
\end{equation}
where $\phi_{\theta}(\cdot)$ represents the GRU-based feature-extraction function, $\theta$ denotes the learnable encoder parameters, and $\mathbf{z}_t$ is the latent feature embedding used by both the spoofing classifier and the DA modules. The spoofing classifier maps the latent representation to a scalar logit through a classification layer as $a_t = g_{\theta_y}(\mathbf{z}_t)$, where $g_{\theta_y}(\cdot)$ denotes the spoofing classification layer parameterized by $\theta_y$, and $a_t$ is the output logit for the input window at time step $t$. The predicted spoofing probability is then obtained as $\widehat{Y}_t = \sigma(a_t)$, where $\sigma(\cdot)$ denotes the sigmoid activation function. Since spoofing detection is formulated as a binary classification problem \citep{zhao2010convex}, the source-domain classification loss is defined as
\begin{equation}
\label{source classification loss}
\mathcal{L}_{\mathrm{cls}}
=
-\frac{1}{n_s}
\sum_{i=1}^{n_s}
\left[
Y_i^s \log \widehat{Y}_i^s
+
(1-Y_i^s)\log(1-\widehat{Y}_i^s)
\right],
\end{equation}
where $n_s$ is the number of source-domain training samples, $Y_i^s$ is the ground-truth source label, and $\widehat{Y}_i^s$ is the predicted spoofing probability. Through this formulation, the GRU encoder learns temporal representations that capture motion consistency and spoofing-induced deviations in GPS trajectory sequences.

\subsubsection{Domain Adaptation Framework}

The GRU encoder described in \Cref{GRU} learns temporal feature representations for GPS spoofing detection. However, when the source and target trajectories follow different distributions, a classifier trained only on source-domain features may not generalize well to the target domain. To address this issue, we incorporate unsupervised DA at the feature level. Specifically, labeled source-domain samples are used for spoofing classification, while unlabeled target-domain samples are used to reduce the discrepancy between source and target feature distributions.

Let $\mathbf{z}_i^s=\phi_{\theta}(\widetilde{X}_i^s)\in\mathbb{R}^{1\times d}$ and $\mathbf{z}_j^t=\phi_{\theta}(\widehat{X}_j^t)\in\mathbb{R}^{1\times d}$ denote the $d$-dimensional latent feature embeddings extracted by the GRU encoder for source and target samples, respectively, where $\widetilde{X}_i^s$ is the normalized source window and $\widehat{X}_j^t$ is the normalized and aligned target window defined in \Cref{eq:aligned_window}. For a mini-batch, the source and target feature matrices are defined as
\begin{equation}
\label{eq:feature_matrices}
\mathbf{Z}_s =
\begin{bmatrix}
\mathbf{z}_1^s\\
\mathbf{z}_2^s\\
\vdots\\
\mathbf{z}_{m_s}^s
\end{bmatrix}
\in \mathbb{R}^{m_s \times d},
\quad
\mathbf{Z}_t =
\begin{bmatrix}
\mathbf{z}_1^t\\
\mathbf{z}_2^t\\
\vdots\\
\mathbf{z}_{m_t}^t
\end{bmatrix}
\in \mathbb{R}^{m_t \times d},
\end{equation}
where $m_s$ and $m_t$ denote the source and target mini-batch sizes, respectively. Each row of $\mathbf{Z}_s$ and $\mathbf{Z}_t$ corresponds to one GRU feature embedding. In this work, DANN-based adversarial alignment is adopted to reduce this discrepancy.

\begin{figure*}[pos=!t]
    \centering
    \includegraphics[width=0.85\textwidth]{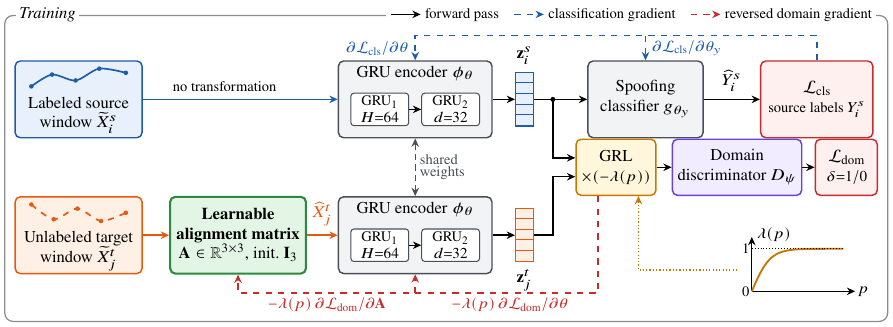}
    \caption{Overall architecture of TA-UAV. The learnable alignment matrix $\mathbf{A}$ transforms the target windows before the shared GRU encoder and is updated only by the reversed domain gradient.}
    \label{fig:ua_uav_architecture}
\end{figure*}

\begin{algorithm}[t]
\caption{TA-UAV Training with the Learnable Alignment Matrix}
\label{alg:zauav_training}
\begin{algorithmic}[1]
\STATE \textbf{Input:} labeled source dataset $\mathcal{S}$, unlabeled target dataset $\mathcal{T}$, total epochs $N_e$, learning rates $\eta$ and $\eta_A$
\STATE \textbf{Initialize:} GRU encoder parameters $\theta$, spoofing classifier parameters $\theta_y$
\STATE Initialize domain discriminator parameters $\psi$
\STATE Initialize alignment matrix $\mathbf{A}=\mathbf{I}_3$

\FOR{epoch $e=1$ to $N_e$}
\FOR{each source-target mini-batch pair}
\STATE Transform target windows using $\mathbf{A}$ (\Cref{eq:aligned_window})
\STATE Extract source and target features
\STATE Predict source-domain spoofing labels
\STATE Calculate source classification loss $\mathcal{L}_{\mathrm{cls}}$ (\Cref{source classification loss})
        \STATE Assign domain labels $\delta=1$ for source and $\delta=0$ for target
        \STATE Compute training progress $p=s/S$
        \STATE Compute adversarial weight $\lambda(p)$ (\Cref{eq:lambda_schedule})
        \STATE Predict domain labels of source and target features using $D_{\psi}$
        \STATE Compute domain loss $\mathcal{L}_{\mathrm{dom}}$ (\Cref{dom_loss})

        \STATE Update spoofing classifier:
        $\theta_y
        \leftarrow
        \theta_y
        -
        \eta
        \frac{\partial \mathcal{L}_{\mathrm{cls}}}
        {\partial \theta_y}$
        \STATE Update domain discriminator:
        $\psi
        \leftarrow
        \psi
        -
        \eta
        \frac{\partial \mathcal{L}_{\mathrm{dom}}}
        {\partial \psi}$
        \STATE Update GRU encoder with the reversed domain gradient:
        $\theta
        \leftarrow
        \theta
        -
        \eta
        \left(
        \frac{\partial \mathcal{L}_{\mathrm{cls}}}{\partial \theta}
        -
        \lambda(p)
        \frac{\partial \mathcal{L}_{\mathrm{dom}}}{\partial \theta}
        \right)$
        \STATE Update alignment matrix with the reversed domain gradient:
        $\mathbf{A}
        \leftarrow
        \mathbf{A}
        +
        \eta_A
        \lambda(p)
        \frac{\partial \mathcal{L}_{\mathrm{dom}}}{\partial \mathbf{A}}$ (\Cref{eq:matrix_update})
\ENDFOR

\ENDFOR
\end{algorithmic}
\end{algorithm}

DANN learns domain-invariant feature representations through adversarial training \citep{nguyen2021domain}. In this approach, the GRU encoder acts as the feature extractor, while an additional domain discriminator is introduced to determine whether a latent feature embedding originates from the source or target domain. Let $D_{\psi}(\cdot)$ denote the domain discriminator parameterized by $\psi$. Given the source and target feature embeddings $\mathbf{z}_i^s$ and $\mathbf{z}_j^t$, the discriminator outputs the probability that a feature belongs to the source domain. The domain label is assigned as $\delta=1$ for source-domain samples and $\delta=0$ for target-domain samples. Therefore, the domain classification loss is defined as
\begin{equation}
\label{dom_loss}
\mathcal{L}_{\mathrm{dom}}
=
-\frac{1}{m_s+m_t}
\left[
\sum_{i=1}^{m_s}
\log D_{\psi}(\mathbf{z}_i^s)
+
\sum_{j=1}^{m_t}
\log
\left(
1-D_{\psi}(\mathbf{z}_j^t)
\right)
\right]
\end{equation}
where $m_s$ and $m_t$ denote the source and target mini-batch sizes, respectively. The discriminator is trained to minimize $\mathcal{L}_{\mathrm{dom}}$, so that it can correctly distinguish source features from target features. In contrast, the GRU feature extractor is trained to confuse the discriminator by producing feature embeddings that are difficult to classify by domain. To achieve domain invariance, DANN employs a GRL during training \citep{osumi2019domain}. The GRL reverses the sign of the gradient of $\mathcal{L}_{\mathrm{dom}}$ and scales it by $\lambda(p)$, i.e., multiplies it by $-\lambda(p)$, effectively maximizing the domain classification loss with respect to the feature extractor while minimizing the spoofing classification loss. The adversarial weight is gradually increased from 0 toward 1 during training as
\begin{equation}
\label{eq:lambda_schedule}
\lambda(p)
=
\frac{2}{1+\exp(-\gamma p)}
-
1,
\end{equation}
where $p=s/S\in[0,1]$ is the normalized training progress, $s$ is the current training step, $S$ is the total number of training steps, and $\gamma$ controls the steepness of the schedule. This schedule suppresses the noisy domain-adversarial gradients at the early stage of training, when the feature representations are not yet informative.

The spoofing label predictor is optimized using the source-domain classification loss:
\begin{equation}
\theta_y
\leftarrow
\theta_y
-
\eta
\frac{\partial \mathcal{L}_{\mathrm{cls}}}{\partial \theta_y},
\end{equation}
where $\theta_y$ denotes the label predictor parameters and $\eta$ is the learning rate. The domain discriminator is optimized to minimize the domain classification loss:
\begin{equation}
\psi
\leftarrow
\psi
-
\eta
\frac{\partial \mathcal{L}_{\mathrm{dom}}}{\partial \psi}.
\end{equation}
For the GRU feature extractor, the gradients from the spoofing classifier and the domain discriminator are combined adversarially and given by
\begin{equation}
\nabla_{\theta}\mathcal{L}_{\mathrm{total}}
=
\frac{\partial \mathcal{L}_{\mathrm{cls}}}{\partial \theta}
-
\lambda(p)
\frac{\partial \mathcal{L}_{\mathrm{dom}}}{\partial \theta}.
\end{equation}
Accordingly, the GRU encoder parameters are updated as
\begin{equation}
\theta
\leftarrow
\theta
-
\eta
\nabla_{\theta}\mathcal{L}_{\mathrm{total}}.
\end{equation}

The overall adversarial training process therefore involves two competing objectives. The domain discriminator learns to separate source and target feature distributions, while the GRU feature extractor learns to make these distributions indistinguishable. As a result, DANN encourages the learned temporal features to be both spoofing-discriminative and invariant to trajectory-induced domain shifts.

\subsubsection{Learnable Alignment Matrix} 
\label{subsec:alignment_matrix}

Although DANN reduces domain discrepancies at the feature level, differences in the temporal and spatial characteristics of normalized GPS trajectories may remain across source and target domains. These residual discrepancies can limit the effectiveness of feature-level alignment alone. To address this issue, TA-UAV introduces a learnable alignment matrix $\mathbf{A}\in\mathbb{R}^{3\times3}$ that is applied to the target-domain input windows before the GRU encoder. The matrix applies a linear transformation to each normalized GPS position in the target-domain window, allowing rotation, rescaling, and mixing of the coordinates to facilitate feature-level domain alignment.

Given a normalized target-domain window
\[
\widetilde{X}_j^t=[\widetilde{\mathbf{p}}_{t-T+1},\ldots,\widetilde{\mathbf{p}}_{t}]^{\top}\in\mathbb{R}^{T\times3},
\]
each normalized GPS position vector in the window is transformed as $\widehat{\mathbf{p}}_{\tau}=\mathbf{A}\widetilde{\mathbf{p}}_{\tau}$, which gives the aligned target window
\begin{equation}
\label{eq:aligned_window}
\widehat{X}_j^t=\widetilde{X}_j^t\mathbf{A}^{\top}\in\mathbb{R}^{T\times3}.
\end{equation}
The target feature embedding used in the domain classification loss in \Cref{dom_loss} is then extracted from the aligned window as $\mathbf{z}_j^t=\phi_{\theta}(\widehat{X}_j^t)$, whereas the source windows are passed to the GRU encoder without transformation, i.e., $\mathbf{z}_i^s=\phi_{\theta}(\widetilde{X}_i^s)$. It is initialized to the identity matrix, $\mathbf{A}=\mathbf{I}_3$, so that the target windows are unchanged at the start of training. The complete target-domain processing pipeline is therefore $X_j^t\rightarrow\widetilde{X}_j^t\rightarrow\widehat{X}_j^t=\widetilde{X}_j^t\mathbf{A}^{\top}\rightarrow\phi_{\theta}(\widehat{X}_j^t)\rightarrow g_{\theta_y}(\phi_{\theta}(\widehat{X}_j^t))$, i.e., raw GPS window, window normalization in \Cref{eq:window_norm}, alignment matrix, GRU encoder, and spoofing classifier, whereas the source-domain windows follow the same pipeline without the alignment matrix. The alignment matrix is learned without target-domain labels. Since the spoofing classification loss in \Cref{source classification loss} depends only on the source-domain windows, $\mathbf{A}$ receives gradients only from the domain classification loss through the GRL and is updated as
\begin{equation}
\label{eq:matrix_update}
\mathbf{A}
\leftarrow
\mathbf{A}
+
\eta_A\,\lambda(p)\,
\frac{\partial \mathcal{L}_{\mathrm{dom}}}{\partial \mathbf{A}},
\end{equation}
where $\eta_A$ is the learning rate of the alignment matrix. Through the GRL of DANN, the alignment matrix is trained to increase the domain classification loss, i.e., to transform the target windows such that the domain discriminator cannot distinguish their features from the source features. In this way, the learnable alignment matrix complements the adversarial training of the GRU encoder by introducing an input-level transformation to facilitate feature-level domain alignment. The overall architecture of TA-UAV is shown in \Cref{fig:ua_uav_architecture}, and the complete training procedure is summarized in \Cref{alg:zauav_training}. 

\section{Experimental Setup and Data Generation}
\label{sec:experimental_setup}

\subsection{UAV Trajectory Dataset Generation}
\label{subsec:uav_dataset_generation}

To generate UAV trajectory data for the proposed TA-UAV, we use a DQN-based three-dimensional trajectory planner.  DQN is a model-free reinforcement learning algorithm that approximates the optimal action-value function using a deep neural network, enabling an agent to learn goal-directed behavior through interaction with the environment \citep{hu2025reinforcement, hu2024reinforcement, momit2026deep, devanga2025deep}. Specifically, the trained DQN policy generates nominal obstacle-aware UAV trajectories under different initial-state regions, which are then used to construct normal and spoofed GPS trajectory windows for source--target DA experiments. The DQN module is used only for data generation and is not part of the proposed spoofing detector. The trajectory-generation problem is formulated as a Markov decision process (MDP), defined by the tuple $\mathcal{M}=(\mathcal{S},\mathcal{A},\mathcal{P},\mathcal{R},\gamma,\mathcal{S}_0)$, where $\mathcal{S}$ is the state space, $\mathcal{A}$ is the action space, $\mathcal{P}(s_{t+1}\mid s_t,a_t)$ is the transition function, $\mathcal{R}(s_t,a_t,s_{t+1})$ is the immediate reward, $\gamma$ is the discount factor, and $\mathcal{S}_0$ is the initial-state distribution. At each time step $t$, the UAV observes $s_t\in\mathcal{S}$, selects $a_t\in\mathcal{A}$ according to the DQN policy, transitions to $s_{t+1}$, and receives reward $R_t$.

\subsubsection{State Representation}

At each time step $t$, the true UAV position is denoted by $\mathbf{p}_t=(x_t,y_t,z_t)$, and the corresponding GPS measurement is modeled as $\mathbf{p}_t^{G}=\mathbf{p}_t+\boldsymbol{\eta}_t$, where $\boldsymbol{\eta}_t \sim \mathcal{N}\left(\mathbf{0},\sigma_{\mathrm{GPS}}^{2}\mathbf{I}_3\right)$ is a zero-mean Gaussian GPS disturbance with standard deviation $\sigma_{\mathrm{GPS}}$ per coordinate. The DQN state is defined as $s_t=\left(d_t^g,v_t^x,v_t^y,v_t^z,\{P_{t,i}^{y},P_{t,i}^{z},d_{t,i}^{o}\}_{i=1}^{N_o}\right)$, where $d_t^g$ is the normalized distance from the GPS-based UAV position $\mathbf{p}_t^{G}$ to the goal; $v_t^x$, $v_t^y$, and $v_t^z$ are the normalized velocity components estimated from consecutive GPS measurements and expressed in a goal-aligned UAV-centered coordinate system; $P_{t,i}^{y}$ and $P_{t,i}^{z}$ are the relative lateral and vertical obstacle coordinates; $d_{t,i}^{o}$ is the normalized distance from $\mathbf{p}_t^{G}$ to obstacle $i$; and $N_o$ is the number of static obstacles.

\subsubsection{Action Space}

At each time step, the UAV selects an action $a_t=(\Delta\psi_t,\Delta v_{z,t})$, where $\Delta\psi_t$ is the heading-angle increment and $\Delta v_{z,t}$ is the vertical-velocity increment. The heading increment is selected from a discrete set spanning $[-20^\circ,20^\circ]$, and the vertical-velocity increment is selected from a discrete set spanning $[-1.0,1.0]$.

\subsubsection{Transition Model}

The UAV dynamics are modeled using a three-dimensional kinematic transition model. Given $a_t=(\Delta\psi_t,\Delta v_{z,t})$, the heading, vertical velocity, and position are updated as
\begin{equation}
\begin{aligned}
\psi_{t+1} &= \psi_t+\Delta\psi_t,&
v_{z,t+1} &= v_{z,t}+\Delta v_{z,t},\\
x_{t+1} &= x_t+v_{xy}\cos(\psi_{t+1}),&
y_{t+1} &= y_t+v_{xy}\sin(\psi_{t+1}),\\
z_{t+1} &= z_t+v_{z,t+1},
\end{aligned}
\label{eq:dqn_position_update}
\end{equation} where $v_{xy}$ denotes the nominal horizontal speed, and the vertical speed is constrained within predefined ascent and descent limits.

\subsubsection{Reward Function}

The reward function guides the UAV toward the goal while penalizing unsafe or inefficient behavior. For a transition $(s_t,a_t,s_{t+1})$, the reward is defined as
\begin{equation}
R_t =
\begin{cases}
R_1, & \text{goal reached},\\
R_2, & \text{collision with an obstacle},\\
R_3, & \text{maximum episode length reached},\\
-\alpha_1 d_t^g-\alpha_2, & \text{otherwise},
\end{cases}
\label{eq:dqn_reward_function}
\end{equation}
where $R_1>0$ is the goal-reaching reward, $R_2<0$ and $R_3<0$ are terminal
penalties for collision and timeout, respectively, $\alpha_1>0$ scales the
distance-to-goal penalty, and $\alpha_2>0$ is a constant step penalty.
The parameters are set to $R_1=20$, $R_2=-20$, $R_3=-20$, $\alpha_1=0.01$,
and $\alpha_2=0.05$.

\subsubsection{DQN-Based Trajectory Collection}

DQN is used to learn the action-value function $Q(s,a;\theta_q)$, where $\theta_q$ denotes the Q-network parameters. During training, transition samples $e_t=(s_t,a_t,R_t,s_{t+1},\omega_t)$ are stored in a replay buffer $\mathcal{H}$, and mini-batches are sampled from $\mathcal{H}$ to reduce temporal correlation. A target network with parameters $\theta_q^{-}$ is used to stabilize learning, and the DQN parameters are optimized by minimizing the temporal-difference loss
\begin{multline}
\label{eq:dqn_td_loss}
\mathcal{L}_{\mathrm{DQN}}
=
\mathbb{E}_{e_t\sim \mathcal{U}(\mathcal{H})}
\Big[
\big(
R_t
+\gamma (1-\omega_t) \max_{a'} Q(s_{t+1},a';\theta_q^{-}) \\
- Q(s_t,a_t;\theta_q)
\big)^2
\Big],
\end{multline}
where $\omega_t=1$ indicates a terminal transition, i.e., the UAV reaches the goal, collides with an obstacle, or reaches the maximum episode length, and $\omega_t=0$ otherwise.
After training, the learned DQN policy is executed to generate nominal UAV trajectories from different initial-state regions. The trained policy achieves a 100\% task-completion rate, reaching the goal without any collision for UAV trajectories initialized from all considered axis-based regions.

\subsection{Trajectory Domain Construction}
\label{subsec:trajectory_domain_construction}

To evaluate TA-UAV under trajectory-induced domain shift, three trajectory domains are constructed using the DQN planner described in \Cref{subsec:uav_dataset_generation}. Specifically, the UAV starts at $(u,1,1)$ with $v_{xy}=3$~m per time step in the $X(50\text{--}100)$ domain, at $(1,u,1)$ with $v_{xy}=2$~m per time step in the $Y(50\text{--}100)$ domain, and at $(1,1,u)$ with $v_{xy}=1$~m per time step in the $Z(50\text{--}100)$ domain, where $u\sim\mathcal{U}(50,100)$ is sampled independently for each flight. For each domain, 5,000 training flights and 3,000 testing flights are generated using different random seeds.

\begin{figure}[pos=!t]
    \centering
    \includegraphics[width=\columnwidth]{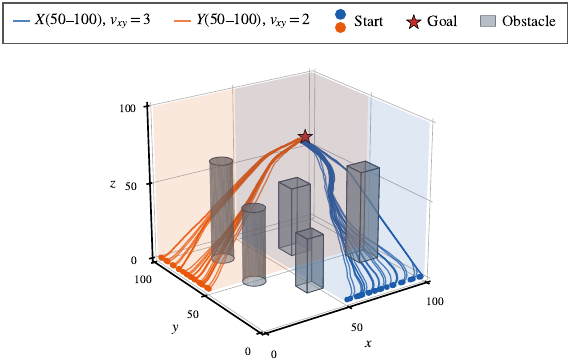}
    \caption{Example flights from the $X(50\text{--}100)$ and $Y(50\text{--}100)$ domains. The UAV starts on the $X$ or $Y$ edge of the flight space with a different horizontal speed and flies to a goal while avoiding different static obstacles.}
    \label{fig:domain_shift_trajectories}
\end{figure}

Spoofed GPS measurements are generated using the random, replay, and stealth attack models described in \Cref{subsec:gps_spoofing_generation}. Following the established attack injection protocol of \citet{hu2025reinforcement}, the main case studies consider a 50\% attack rate. The robustness of the proposed framework under varying attack rates is further evaluated in \Cref{fig:attack_rate_random}.
For each source--target pair, 20\% of the source training flights are randomly held out as a validation set for early stopping and model selection, and the remaining 80\% are used for training. Because this split is performed at the flight level, windows from the same flight never appear in both the training and validation sets. All target training flights are used without labels for domain alignment, and the target testing flights are used only for the final evaluation. Every ordered pair of the three domains is used as a source--target pair, which gives the six pairs $X\rightarrow Y$, $X\rightarrow Z$, $Y\rightarrow X$, $Y\rightarrow Z$, $Z\rightarrow X$, and $Z\rightarrow Y$, where $X$, $Y$, and $Z$ denote the $X(50\text{--}100)$, $Y(50\text{--}100)$, and $Z(50\text{--}100)$ domains, respectively. This setting follows the standard transductive unsupervised domain adaptation protocol, in which target-domain labels are unavailable during training and are used only for final evaluation.

\section{Case Studies}
\label{sec:experimental_results}
\label{subsec:gps_spoofing_generation}

We evaluate the effectiveness of the proposed TA-UAV framework against three types of GPS spoofing attacks, namely random, replay, and stealth attacks. In random attacks, the attacker has no prior knowledge of the UAV state and places the spoofed GPS position at an arbitrary location within the operating region. In replay attacks, the attacker has partial knowledge of the UAV's past trajectory and replaces the current GPS measurement with a previously recorded UAV position. In stealth attacks, the attacker has approximate knowledge of the UAV's current position and generates spoofed positions within a bounded range around it.
The same trained model is evaluated separately on the target-domain test data under random, replay, and stealth attack scenarios.

The computational efficiency of the proposed TA-UAV is evaluated to examine its suitability for real-time onboard UAV deployment. On a laptop Central Processing Unit (CPU) using a single thread, the average online inference time per detection window is 0.97~ms, including window normalization, the alignment matrix, the GRU encoder, and the classifier. To further evaluate onboard deployment feasibility, the proposed detector is also tested on a Jetson Orin Nano Super Developer Kit (Jetson) and a Raspberry Pi 5 8GB (RP5). For runtime evaluation, 100 inference runs are conducted for each platform. The average online computation time per detection window is approximately 2.75~ms on the Jetson CPU and 4.58~ms on the RP5 CPU. All embedded-platform inference tests are conducted strictly on the CPU to better mimic resource-constrained onboard UAV processors. In addition, the proposed model requires only 22.7K trainable parameters and approximately 671.4K Floating Point Operations (FLOPs) per inference window, indicating a lightweight architecture with low computational and memory requirements.

\input{tables/table_random}

\subsection{Random Attack}
In a random attack, the attacker replaces the nominal GPS measurement with a false position randomly selected within the UAV operating region. Let $\mathbf{p}_t^{G}$ denote the nominal GPS measurement at time step $t$, and let $\widetilde{\mathbf{p}}_t^{G}$ denote the GPS measurement observed under spoofing. For normal samples, the GPS measurement is unchanged, i.e., $\widetilde{\mathbf{p}}_t^{G}=\mathbf{p}_t^{G}$. Let $\mathbf{p}_t^{r}=[x_t^{r},y_t^{r},z_t^{r}]^{\top}$ denote the randomly selected spoofed position. The random attack is generated as
\begin{equation}
\begin{alignedat}{2}
x_t^{r} &\sim \mathcal{U}(x_{\min},x_{\max}),
\qquad&
y_t^{r} &\sim \mathcal{U}(y_{\min},y_{\max}), \\
z_t^{r} &\sim \mathcal{U}(z_{\min},z_{\max}),
\qquad&
\widetilde{\mathbf{p}}_t^{G}
&= \mathbf{p}_t^{r}.
\end{alignedat}
\label{eq:random_attack_sampling}
\end{equation}
where $x_{\min}$, $x_{\max}$, $y_{\min}$, $y_{\max}$, $z_{\min}$, and $z_{\max}$ denote the workspace boundaries that limit the attacker’s spoofed positions, so that the spoofed GPS position is a false location within the operating region rather than the nominal GPS measurement.

\begin{figure}[pos=!t]
\centering
\includegraphics[width=\columnwidth]{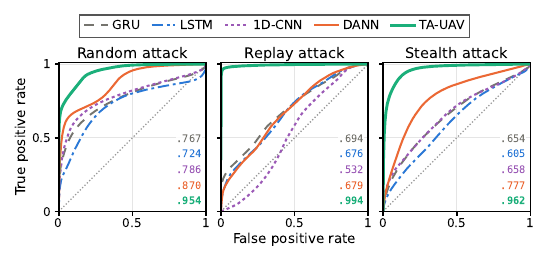}
\caption{Mean ROC curve per attack (vertical average of the 6 source--target pairs on a common false positive rate grid).}
\label{fig:roc_mean}
\end{figure}

We compare TA-UAV with four baselines: the source-only GRU, LSTM, and 1D-CNN detectors and DANN. The source-only baselines are trained only on the labeled source-domain windows without DA, showing how conventional sequence-based detectors perform when deployed on a new trajectory domain and whether changing the sequence model alone can address the trajectory-induced domain shift. DANN uses the same GRU encoder, domain discriminator, and annealed adversarial weight as TA-UAV but without the alignment matrix, so that the comparison between DANN and TA-UAV isolates the contribution of the alignment matrix. \Cref{tab:det_random} reports the detection results under the random attack. The source-only GRU, LSTM, and 1D-CNN models achieve high recall (above 0.92 in every pair) but low precision (0.48--0.66), indicating that they label most target-domain windows as spoofed when the flight trajectories differ from those of the source domain. Averaged over the six source--target pairs, their F1-scores are 0.712, 0.712, and 0.686, respectively, showing that changing the sequence model does not resolve the trajectory-induced domain shift. DANN raises the average F1-score to 0.857, but its performance remains limited when $Z(50\text{--}100)$ is the target domain, with F1-scores of 0.683 for $X(50\text{--}100)\rightarrow Z(50\text{--}100)$ and 0.781 for $Y(50\text{--}100)\rightarrow Z(50\text{--}100)$. TA-UAV achieves the highest F1-score in all six pairs, with an average accuracy of 0.926, precision of 0.902, recall of 0.966, and F1-score of 0.931. The largest gains over DANN occur in the most difficult pairs, where the F1-score increases from 0.683 to 0.792 for $X(50\text{--}100)\rightarrow Z(50\text{--}100)$ and from 0.781 to 0.890 for $Y(50\text{--}100)\rightarrow Z(50\text{--}100)$. These improvements mainly come from higher precision, indicating that the input-level alignment reduces false alarms on target-domain trajectories while maintaining a high detection rate. The Receiver Operating Characteristic (ROC) curves in \Cref{fig:roc_mean} confirm this trend independently of the decision threshold. TA-UAV reaches a mean Area Under the ROC Curve (ROC-AUC) of 0.954 under the random attack, compared with 0.870 for DANN and 0.724--0.786 for the source-only baselines.

\begin{figure}[pos=!t]
\centering
\includegraphics[width=\columnwidth]{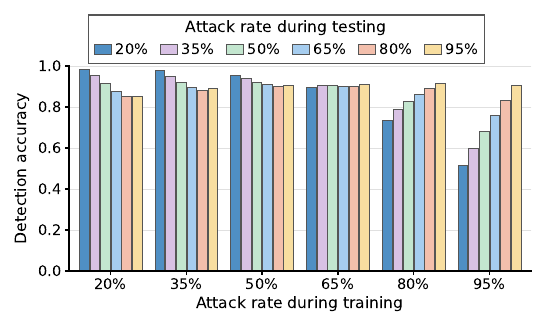}
\caption{Detection accuracy of TA-UAV under the random attack for different attack rates during training and testing, averaged over the six source--target pairs.}
\label{fig:attack_rate_random}
\end{figure}

To further assess the impact of the attack rate during training on the performance of TA-UAV and its robustness under varying attack rates during testing, TA-UAV is trained using attack rates of 20\%, 35\%, 50\%, 65\%, 80\%, and 95\%, respectively, where the attack rate denotes the probability that the GPS measurement is spoofed at each time step, and each trained model is evaluated under the same set of attack rates. \Cref{fig:attack_rate_random} shows the average detection accuracy over the six source--target pairs for each scenario under the random attack. The models trained with 20\% and 35\% attack rates achieve the highest accuracy when tested under 20\% and 35\% attack rates, reaching approximately 0.99 when both training and testing use a 20\% attack rate, but their accuracy decreases to approximately 0.85--0.89 under the 80\% and 95\% testing attack rates. The models trained with 50\% and 65\% attack rates exhibit the most stable performance, with accuracy remaining between approximately 0.90 and 0.95 under all testing attack rates. The model trained with an 80\% attack rate achieves the highest accuracy under the 95\% testing attack rate, approximately 0.92, but its accuracy drops to approximately 0.74 under the 20\% testing attack rate. These results suggest that the training data distribution influences the detection performance of TA-UAV across different testing attack rates.

\input{tables/table_replay}

\subsection{Replay Attack}

In a replay attack, the attacker is assumed to have access to the UAV's previously traversed GPS locations and reuses an earlier GPS measurement as the current GPS signal. The spoofed GPS measurement under the replay attack is defined as
\begin{equation}
\widetilde{\mathbf{p}}_t^{G}
=
\mathbf{p}_{\tau(t)}^{G},
\qquad
\tau(t)=
\arg\max_{k}
\left\{
k \mid k<t,\; k \bmod L = 0
\right\},
\label{eq:replay_spoofing}
\end{equation}
where $L$ denotes the replay interval, set to $L=10$ in this study. Since $\tau(t)<t$, the injected GPS measurement corresponds to a previously observed UAV location rather than the current nominal GPS position. Therefore, the replay attack produces temporally plausible but outdated GPS measurements, making it more challenging to detect than the random attack.

\Cref{tab:det_replay} reports the detection results under the replay attack. The source-only baselines again show high recall but low precision, with average F1-scores of 0.672, 0.675, and 0.678 for GRU, LSTM, and 1D-CNN, respectively. Unlike the random attack, DANN does not improve detection under the replay attack. Its average F1-score is 0.639, which is lower than that of the source-only GRU, and its F1-score drops to 0.489 for $X(50\text{--}100)\rightarrow Z(50\text{--}100)$ and 0.622 for $Y(50\text{--}100)\rightarrow Z(50\text{--}100)$. Its average recall also falls to 0.654, suggesting that feature-level adversarial alignment alone does not retain the temporal cues of replayed positions in the target domain. In contrast, TA-UAV achieves an average accuracy of 0.977, precision of 0.982, recall of 0.970, and F1-score of 0.975. Its F1-score exceeds 0.98 in five of the six pairs, and the lowest value, 0.915 for $X(50\text{--}100)\rightarrow Z(50\text{--}100)$, is still 0.426 higher than that of DANN. Across the six pairs, TA-UAV improves the F1-score over DANN by 0.196 to 0.426, showing that the input-level alignment plays a key role in transferring replay detection across trajectory domains. The ROC analysis in \Cref{fig:roc_mean} shows the same pattern. The source-only baselines and DANN reach mean ROC-AUC values of only 0.532--0.694 and fall close to chance level in several pairs, whereas TA-UAV reaches 0.994.

\input{tables/table_stealth}

\subsection{Stealth Attack}

Following the stealth attack model of \citet{hu2025reinforcement}, we consider a bounded-offset spoofing strategy in which the attacker constrains the spoofed position to lie within a bounded neighborhood around the nominal GPS position. Specifically, the spoofed GPS measurement is generated as
\begin{equation}
\widetilde{\mathbf{p}}_t^{G}=\mathbf{p}_t^{G}+\boldsymbol{\delta}_t,\qquad
r_{\min}\le\left\lVert \boldsymbol{\delta}_t \right\rVert_2\le r_{\max},
\end{equation}
where $\boldsymbol{\delta}_t$ is the spoofing offset. Here, $r_{\min}$ and $r_{\max}$ define the inner and outer bounds of the stealth attack region, respectively. In this study, the inner and outer radii are set to $r_{\min}=5$~m and $r_{\max}=9$~m. 

\Cref{tab:det_stealth} reports the detection results under the stealth attack. Because the stealth attack keeps the spoofed positions within 5--9~m of the nominal trajectory, it is the most difficult attack for the source-only baselines, whose average F1-scores are 0.656, 0.657, and 0.651 for GRU, LSTM, and 1D-CNN, respectively, with an average precision of about 0.52. DANN increases the average F1-score only to 0.690, and its F1-score for $Z(50\text{--}100)\rightarrow X(50\text{--}100)$ (0.551) is lower than that of the source-only GRU (0.638). TA-UAV achieves the highest F1-score in all six pairs, with an average accuracy of 0.902, precision of 0.900, recall of 0.903, and F1-score of 0.899. Its F1-score ranges from 0.838 for $X(50\text{--}100)\rightarrow Z(50\text{--}100)$ to 0.962 for $Y(50\text{--}100)\rightarrow Z(50\text{--}100)$, and its improvement over DANN ranges from 0.092 to 0.295, with the largest gain for $Z(50\text{--}100)\rightarrow X(50\text{--}100)$. Although the stealth attack remains the most challenging of the three attacks, TA-UAV maintains balanced precision and recall, indicating effective detection of the evaluated spoofing offsets on held-out target-domain test flights. Under the stealth attack, the mean ROC-AUC of TA-UAV is 0.962, compared with 0.777 for DANN and 0.605--0.658 for the source-only baselines.

\section{Discussion}
\label{sec:discussion}

\subsection{Feature Alignment Analysis}
\label{subsec:feature_alignment}

To further evaluate the effect of DA at the feature level, t-SNE visualization \citep{van2008visualizing} and Wasserstein distance \citep{villani2009wasserstein} are used to compare the source and target feature distributions before and after DA. The t-SNE plots provide a qualitative visualization of the learned GRU embeddings by projecting the high-dimensional feature representations into a two-dimensional space. This allows visual inspection of whether source and target samples form separate domain-dependent clusters or become better mixed after adaptation. In contrast, the Wasserstein distance provides a quantitative measure of the distribution discrepancy between source and target features. A smaller Wasserstein distance indicates that the learned source and target feature distributions are closer in the latent space, suggesting improved feature-level domain alignment. The Wasserstein distance is computed between the last-layer features of the source and target windows, after normalizing the features by the spread of the source features so that models with different feature scales can be compared.

\input{tables/table_persistent_replay}

\begin{figure}[pos=!t]
    \centering
    \includegraphics[width=\columnwidth]{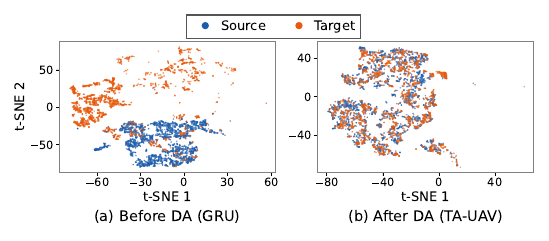}
    \caption{t-SNE visualization of spoofed source and target samples in the learned feature space for the Z(50--100) $\rightarrow$ X(50--100) domain shift.
    (a) Before DA (GRU), source and target spoofed samples form separate domain-dependent clusters.
    (b) After DA with TA-UAV, source and target samples overlap, indicating improved domain alignment.}
    \label{fig:tsne_da}
\end{figure}

\begingroup\brokenpenalty=0\relax
As shown in \Cref{fig:tsne_da}, for the $Z(50\text{--}100)\rightarrow X(50\text{--}100)$ pair, the source and target samples form separate clusters before DA, indicating that the GRU encoder learns trajectory-dependent representations when trained only on the source domain. This separation shows that the feature space still contains domain-specific information caused by different UAV starting regions, flight velocities, path geometries, and obstacle-avoidance behaviors. After applying TA-UAV, the spoofed source and target samples overlap in the feature space. This indicates that TA-UAV reduces trajectory-induced domain discrepancy and encourages the encoder to learn more domain-invariant representations of spoofed trajectories.\par\endgroup

\begin{figure}[pos=t]
    \centering
    \includegraphics[width=\columnwidth]{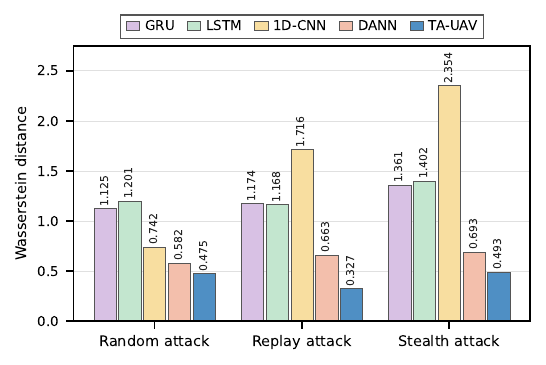}
    \caption{Wasserstein distance between source and target feature distributions for GRU, LSTM, and 1D-CNN (without DA), DANN, and TA-UAV under each attack, averaged over the six source--target pairs.}
    \label{fig:wasserstein_bar}
\end{figure}

The Wasserstein distance results in \Cref{fig:wasserstein_bar} further support this observation. Without DA, the source-only GRU, LSTM, and 1D-CNN models show large source--target distances, ranging from 0.742 to 2.354 across the three attacks. DANN reduces the distance to 0.582, 0.663, and 0.693 under the random, replay, and stealth attacks, respectively, and TA-UAV achieves the lowest distance under all three attacks, with values of 0.475, 0.327, and 0.493. Compared with the source-only GRU, TA-UAV reduces the Wasserstein distance by 57.8\%, 72.1\%, and 63.8\% under the random, replay, and stealth attacks, respectively, corresponding to an average reduction of approximately 64.6\%. The largest reduction occurs under the replay attack, where TA-UAV also shows the largest F1-score improvement over DANN in \Cref{tab:det_replay}. These results suggest that TA-UAV reduces feature-level distribution mismatch while improving target-domain spoofing detection performance, as reported in \Cref{tab:det_random,tab:det_replay,tab:det_stealth}.

\subsection{Detection Performance of TA-UAV under Persistent Attacks}
\label{subsec:persistent_replay}

To examine whether TA-UAV remains effective under persistent attacks, it is tested on target-domain test flights containing persistent replay attacks of duration $D\in\{10,15,20\}$ time steps.

\input{tables/table_ablation}

\Cref{tab:persistent_replay} reports the results averaged over the six source--target pairs. The source-only GRU, LSTM, and 1D-CNN models show high recall (0.877--0.945) but low precision (0.535--0.558) and False Positive Rates (FPRs) of 0.699--0.724 for all durations, resulting in F1-scores of only 0.665--0.701. The 1D-CNN obtains a higher recall than TA-UAV for $D=15$ and $D=20$, but only because it classifies most target-domain windows as spoofed, as indicated by its FPRs of 0.716 and 0.714. DANN reduces the FPR to 0.325--0.338 but also lowers the recall to 0.645--0.666, and its F1-score remains between 0.647 and 0.657. TA-UAV achieves the highest accuracy, precision, and F1-score and the lowest FPR for every duration. Its F1-score is 0.945 at $D=10$ and decreases gradually to 0.928 and 0.916 as $D$ increases to 15 and 20, respectively, remaining 0.269--0.288 higher than that of DANN. The decrease mainly comes from recall, which falls from 0.942 to 0.892, whereas the precision remains at least 0.944 and the FPR does not exceed 0.049. Overall, these results show that TA-UAV maintains high detection performance under persistent replay attacks lasting up to 20 consecutive time steps, achieving F1-scores above 0.91.

\subsection{Compatibility of TA-UAV with Different Domain Adaptation Methods}
\label{subsec:alignment_compatibility}

To examine whether the TA-UAV framework is effective only with DANN or can also improve other feature-level DA methods, DANN in TA-UAV is replaced with three widely used discrepancy-based methods: CORAL \citep{sun2016deep}, which aligns the second-order statistics of the source and target features; MMD \citep{gretton2012kernel,long2015learning}, which minimizes the discrepancy between the source and target feature distributions using a multi-bandwidth Gaussian kernel; and JAN \citep{long2017deep}, which minimizes the discrepancy between the joint distributions of the features and the predicted class probabilities. Since these methods reduce different types of distribution discrepancy and do not rely on adversarial training, which can be unstable, they may be preferred over DANN in practical applications. Evaluating the alignment matrix with these methods therefore verifies that its benefit is not tied to the adversarial training of DANN. For each method, the same GRU encoder and training settings are used, and the alignment matrix is applied to the target-domain input windows and trained only through the corresponding DA loss. \Cref{tab:ablation} reports the average accuracy, precision, recall, and F1-score over the six source--target pairs for each method with and without the alignment matrix.

Without the alignment matrix, feature-level alignment alone provides limited improvement. CORAL achieves average F1-scores of only 0.727, 0.681, and 0.667 under the random, replay, and stealth attacks, respectively. Its recall remains high (0.870--0.961), but its precision is only 0.543--0.589, indicating that it classifies most target-domain windows as spoofed. MMD and JAN perform better under the random attack, with an F1-score of 0.845, but their F1-scores drop to 0.626 and 0.625 under the replay attack, where both precision and recall fall to 0.600--0.658, and remain below 0.70 under the stealth attack. Adding the alignment matrix improves all three methods under every attack. The F1-score increases by 0.070--0.166 under the random attack, 0.281--0.309 under the replay attack, and 0.176--0.216 under the stealth attack. For CORAL, the gain comes mainly from higher precision, which increases to 0.841, 0.953, and 0.881 under the random, replay, and stealth attacks, respectively, while for MMD and JAN under the replay attack, both precision and recall increase above 0.93. As a result, every combination achieves an F1-score above 0.86 under all three attacks. This trend is consistent with the improvement from DANN to TA-UAV in \Cref{tab:det_random,tab:det_replay,tab:det_stealth}, showing that the alignment matrix is not specific to DANN but acts as a general input-level component that complements different feature-level DA methods.

To examine the geometric behavior of the learned alignment matrix, we analyzed the singular values and condition numbers of alignment matrices obtained from six source–target pairs and 10 random seeds. The median condition numbers ranged from 1.52 to 3.78, and most matrices had a minimum singular value of at least 0.27, indicating that most learned transformations avoided severe dimensional compression.

\section{Conclusion}
\label{sec:conclusion}

This study investigates UAV GPS spoofing detection under trajectory-induced domain shift, where the deployment flights differ from the training flights in their initial-state region and flight velocity. We formulate the problem as an unsupervised DA task, in which labeled source-domain GPS trajectory windows and unlabeled target-domain trajectory windows are used during training to improve detection performance on target-domain flight trajectories. The proposed TA-UAV framework employs a GRU-based temporal encoder to learn spoofing-discriminative motion representations from raw GPS position windows and uses DANN-based adversarial alignment with an annealed adaptation weight to reduce the distribution mismatch between the source and target trajectory domains. In addition, TA-UAV introduces a learnable alignment matrix that transforms the target-domain GPS windows before the shared encoder and is trained through the reversed domain-adversarial gradient. The effectiveness of TA-UAV is evaluated across six source--target trajectory-domain pairs, where the detector is trained on combined random, replay, and stealth GPS spoofing attacks and tested separately on each attack, and its performance is compared with source-only GRU, LSTM, and 1D-CNN baselines and with DANN. TA-UAV achieves average F1-scores of 0.931, 0.975, and 0.899 under the random, replay, and stealth attacks, respectively, improving the F1-score by 21.9, 29.7, and 24.2 percentage points compared with the best source-only baseline and by 7.4, 33.6, and 20.9 percentage points compared with DANN. Furthermore, t-SNE visualization and Wasserstein-distance analysis show that TA-UAV reduces the feature-level distribution gap between the source and target trajectory domains, achieving an average relative reduction of approximately 64.6\% in the source--target Wasserstein distance compared with the source-only GRU. TA-UAV also maintains high F1-scores under persistent attacks and is further evaluated across different training and testing attack rates. The compatibility study further shows that the alignment matrix also improves CORAL, MMD, and JAN under all three attacks, indicating that it acts as a general input-level component for feature-level DA.

Future work will focus on validating the proposed framework using real-world UAV flight data. Additionally, multi-sensor spoofing detection and online adaptation represent promising research directions for improving robustness during long-term autonomous UAV operation.

\bibliographystyle{cas-model2-names}
\bibliography{references}

\end{document}

%% file: tables/table_random.tex
\begin{table*}[!htbp]
\centering
\setlength{\tabcolsep}{3.5pt}
\caption{Case Study I: Detection results under the random attack for different source--target trajectory domains. Mean over 10 seeds, with F1 as mean $\pm$ standard deviation; best value in each column in bold.}
\label{tab:det_random}
\footnotesize
\begin{tabular}{l|cccc|cccc|cccc}
\hline\hline
\multirow{3}{*}{Method} & \multicolumn{4}{c|}{Source: X(50--100)} & \multicolumn{4}{c|}{Source: X(50--100)} & \multicolumn{4}{c}{Source: Y(50--100)} \\
 & \multicolumn{4}{c|}{Target: Y(50--100)} & \multicolumn{4}{c|}{Target: Z(50--100)} & \multicolumn{4}{c}{Target: X(50--100)} \\
\cline{2-13}
 & Acc & Prec & Rec & F1 & Acc & Prec & Rec & F1 & Acc & Prec & Rec & F1 \\
\hline
GRU & 0.713 & 0.631 & 0.976 & 0.767$\pm$0.014 & 0.461 & 0.477 & 0.926 & 0.630$\pm$0.008 & 0.722 & 0.632 & 0.984 & 0.770$\pm$0.015 \\
LSTM & 0.669 & 0.596 & \textbf{0.978} & 0.740$\pm$0.015 & 0.462 & 0.478 & 0.931 & 0.631$\pm$0.005 & 0.715 & 0.626 & \textbf{0.989} & 0.766$\pm$0.015 \\
1D-CNN & 0.620 & 0.561 & 0.966 & 0.710$\pm$0.009 & 0.467 & 0.480 & \textbf{0.940} & 0.636$\pm$0.003 & 0.725 & 0.637 & 0.968 & 0.768$\pm$0.011 \\
DANN & 0.934 & 0.911 & 0.957 & 0.934$\pm$0.006 & 0.619 & 0.584 & 0.827 & 0.683$\pm$0.022 & 0.938 & 0.922 & 0.950 & 0.936$\pm$0.006 \\
\textbf{TA-UAV (Ours)} & \textbf{0.956} & \textbf{0.941} & 0.970 & \textbf{0.955}$\pm$0.009 & \textbf{0.763} & \textbf{0.703} & 0.909 & \textbf{0.792}$\pm$0.035 & \textbf{0.984} & \textbf{0.980} & 0.986 & \textbf{0.983}$\pm$0.004 \\
\hline\hline
\multirow{3}{*}{Method} & \multicolumn{4}{c|}{Source: Y(50--100)} & \multicolumn{4}{c|}{Source: Z(50--100)} & \multicolumn{4}{c}{Source: Z(50--100)} \\
 & \multicolumn{4}{c|}{Target: Z(50--100)} & \multicolumn{4}{c|}{Target: X(50--100)} & \multicolumn{4}{c}{Target: Y(50--100)} \\
\cline{2-13}
 & Acc & Prec & Rec & F1 & Acc & Prec & Rec & F1 & Acc & Prec & Rec & F1 \\
\hline
GRU & 0.475 & 0.484 & 0.936 & 0.638$\pm$0.006 & 0.625 & 0.559 & 0.975 & 0.711$\pm$0.015 & 0.702 & 0.624 & 0.964 & 0.757$\pm$0.015 \\
LSTM & 0.475 & 0.485 & 0.944 & 0.640$\pm$0.006 & 0.634 & 0.566 & 0.969 & 0.714$\pm$0.017 & 0.738 & 0.658 & 0.956 & 0.779$\pm$0.023 \\
1D-CNN & 0.469 & 0.481 & 0.938 & 0.636$\pm$0.002 & 0.559 & 0.517 & 0.957 & 0.672$\pm$0.008 & 0.602 & 0.551 & 0.943 & 0.695$\pm$0.018 \\
DANN & 0.756 & 0.707 & 0.874 & 0.781$\pm$0.019 & 0.887 & 0.841 & 0.943 & 0.888$\pm$0.033 & 0.918 & 0.884 & 0.956 & 0.919$\pm$0.009 \\
\textbf{TA-UAV (Ours)} & \textbf{0.883} & \textbf{0.833} & \textbf{0.956} & \textbf{0.890}$\pm$0.014 & \textbf{0.981} & \textbf{0.971} & \textbf{0.989} & \textbf{0.980}$\pm$0.003 & \textbf{0.987} & \textbf{0.985} & \textbf{0.989} & \textbf{0.987}$\pm$0.001 \\
\hline\hline
\end{tabular}
\end{table*}

%% file: tables/table_replay.tex
\begin{table*}[!htbp]
\centering
\setlength{\tabcolsep}{3.5pt}
\caption{Case Study II: Detection results under the replay attack for different source--target trajectory domains. Mean over 10 seeds, with F1 as mean $\pm$ standard deviation; best value in each column in bold.}
\label{tab:det_replay}
\footnotesize
\begin{tabular}{l|cccc|cccc|cccc}
\hline\hline
\multirow{3}{*}{Method} & \multicolumn{4}{c|}{Source: X(50--100)} & \multicolumn{4}{c|}{Source: X(50--100)} & \multicolumn{4}{c}{Source: Y(50--100)} \\
 & \multicolumn{4}{c|}{Target: Y(50--100)} & \multicolumn{4}{c|}{Target: Z(50--100)} & \multicolumn{4}{c}{Target: X(50--100)} \\
\cline{2-13}
 & Acc & Prec & Rec & F1 & Acc & Prec & Rec & F1 & Acc & Prec & Rec & F1 \\
\hline
GRU & 0.665 & 0.592 & \textbf{0.987} & 0.740$\pm$0.003 & 0.556 & 0.529 & 0.949 & 0.679$\pm$0.006 & 0.542 & 0.510 & 0.879 & 0.645$\pm$0.014 \\
LSTM & 0.662 & 0.591 & 0.982 & 0.738$\pm$0.004 & 0.549 & 0.525 & 0.943 & 0.674$\pm$0.008 & 0.547 & 0.513 & 0.895 & 0.652$\pm$0.008 \\
1D-CNN & 0.669 & 0.596 & 0.983 & 0.742$\pm$0.004 & 0.558 & 0.529 & \textbf{0.956} & 0.681$\pm$0.002 & 0.597 & 0.543 & 0.937 & 0.688$\pm$0.006 \\
DANN & 0.804 & 0.827 & 0.752 & 0.788$\pm$0.018 & 0.521 & 0.519 & 0.463 & 0.489$\pm$0.019 & 0.639 & 0.600 & 0.718 & 0.654$\pm$0.030 \\
\textbf{TA-UAV (Ours)} & \textbf{0.984} & \textbf{0.984} & 0.983 & \textbf{0.984}$\pm$0.005 & \textbf{0.921} & \textbf{0.963} & 0.873 & \textbf{0.915}$\pm$0.044 & \textbf{0.986} & \textbf{0.976} & \textbf{0.995} & \textbf{0.985}$\pm$0.012 \\
\hline\hline
\multirow{3}{*}{Method} & \multicolumn{4}{c|}{Source: Y(50--100)} & \multicolumn{4}{c|}{Source: Z(50--100)} & \multicolumn{4}{c}{Source: Z(50--100)} \\
 & \multicolumn{4}{c|}{Target: Z(50--100)} & \multicolumn{4}{c|}{Target: X(50--100)} & \multicolumn{4}{c}{Target: Y(50--100)} \\
\cline{2-13}
 & Acc & Prec & Rec & F1 & Acc & Prec & Rec & F1 & Acc & Prec & Rec & F1 \\
\hline
GRU & 0.585 & 0.546 & 0.953 & 0.694$\pm$0.008 & 0.473 & 0.465 & 0.742 & 0.572$\pm$0.012 & 0.653 & 0.601 & 0.836 & 0.700$\pm$0.013 \\
LSTM & 0.561 & 0.533 & 0.927 & 0.677$\pm$0.010 & 0.502 & 0.484 & 0.784 & 0.599$\pm$0.014 & 0.663 & 0.608 & 0.852 & 0.710$\pm$0.010 \\
1D-CNN & 0.563 & 0.534 & 0.930 & 0.678$\pm$0.005 & 0.469 & 0.465 & 0.805 & 0.590$\pm$0.014 & 0.633 & 0.584 & 0.843 & 0.690$\pm$0.019 \\
DANN & 0.626 & 0.624 & 0.622 & 0.622$\pm$0.029 & 0.564 & 0.534 & 0.632 & 0.579$\pm$0.020 & 0.698 & 0.672 & 0.735 & 0.702$\pm$0.015 \\
\textbf{TA-UAV (Ours)} & \textbf{0.986} & \textbf{0.986} & \textbf{0.985} & \textbf{0.985}$\pm$0.002 & \textbf{0.992} & \textbf{0.993} & \textbf{0.990} & \textbf{0.991}$\pm$0.003 & \textbf{0.992} & \textbf{0.989} & \textbf{0.996} & \textbf{0.992}$\pm$0.002 \\
\hline\hline
\end{tabular}
\end{table*}

%% file: tables/table_stealth.tex
\begin{table*}[!htbp]
\centering
\setlength{\tabcolsep}{3.5pt}
\caption{Case Study III: Detection results under the stealth attack for different source--target trajectory domains. Mean over 10 seeds, with F1 as mean $\pm$ standard deviation; best value in each column in bold.}
\label{tab:det_stealth}
\footnotesize
\begin{tabular}{l|cccc|cccc|cccc}
\hline\hline
\multirow{3}{*}{Method} & \multicolumn{4}{c|}{Source: X(50--100)} & \multicolumn{4}{c|}{Source: X(50--100)} & \multicolumn{4}{c}{Source: Y(50--100)} \\
 & \multicolumn{4}{c|}{Target: Y(50--100)} & \multicolumn{4}{c|}{Target: Z(50--100)} & \multicolumn{4}{c}{Target: X(50--100)} \\
\cline{2-13}
 & Acc & Prec & Rec & F1 & Acc & Prec & Rec & F1 & Acc & Prec & Rec & F1 \\
\hline
GRU & 0.659 & 0.595 & 0.904 & 0.718$\pm$0.006 & 0.462 & 0.476 & 0.849 & 0.610$\pm$0.012 & 0.568 & 0.525 & 0.925 & 0.670$\pm$0.004 \\
LSTM & 0.641 & 0.580 & 0.911 & 0.709$\pm$0.008 & 0.446 & 0.467 & \textbf{0.852} & 0.603$\pm$0.014 & 0.562 & 0.521 & \textbf{0.938} & 0.670$\pm$0.005 \\
1D-CNN & 0.665 & 0.605 & 0.876 & 0.715$\pm$0.003 & 0.439 & 0.462 & 0.822 & 0.592$\pm$0.008 & 0.615 & 0.556 & 0.930 & 0.696$\pm$0.003 \\
DANN & 0.828 & 0.813 & 0.833 & 0.823$\pm$0.011 & 0.695 & 0.752 & 0.572 & 0.646$\pm$0.071 & 0.699 & 0.687 & 0.670 & 0.678$\pm$0.018 \\
\textbf{TA-UAV (Ours)} & \textbf{0.918} & \textbf{0.911} & \textbf{0.919} & \textbf{0.915}$\pm$0.013 & \textbf{0.855} & \textbf{0.928} & 0.767 & \textbf{0.838}$\pm$0.038 & \textbf{0.924} & \textbf{0.910} & 0.932 & \textbf{0.921}$\pm$0.012 \\
\hline\hline
\multirow{3}{*}{Method} & \multicolumn{4}{c|}{Source: Y(50--100)} & \multicolumn{4}{c|}{Source: Z(50--100)} & \multicolumn{4}{c}{Source: Z(50--100)} \\
 & \multicolumn{4}{c|}{Target: Z(50--100)} & \multicolumn{4}{c|}{Target: X(50--100)} & \multicolumn{4}{c}{Target: Y(50--100)} \\
\cline{2-13}
 & Acc & Prec & Rec & F1 & Acc & Prec & Rec & F1 & Acc & Prec & Rec & F1 \\
\hline
GRU & 0.487 & 0.489 & 0.887 & 0.631$\pm$0.007 & 0.515 & 0.494 & 0.902 & 0.638$\pm$0.003 & 0.594 & 0.549 & 0.867 & 0.672$\pm$0.002 \\
LSTM & 0.497 & 0.495 & 0.895 & 0.638$\pm$0.008 & 0.522 & 0.498 & 0.902 & 0.641$\pm$0.004 & 0.607 & 0.557 & 0.877 & 0.681$\pm$0.005 \\
1D-CNN & 0.448 & 0.468 & 0.840 & 0.601$\pm$0.007 & 0.513 & 0.493 & \textbf{0.944} & 0.647$\pm$0.006 & 0.547 & 0.516 & 0.898 & 0.656$\pm$0.010 \\
DANN & 0.776 & 0.794 & 0.739 & 0.765$\pm$0.024 & 0.604 & 0.596 & 0.513 & 0.551$\pm$0.020 & 0.702 & 0.710 & 0.642 & 0.674$\pm$0.025 \\
\textbf{TA-UAV (Ours)} & \textbf{0.963} & \textbf{0.961} & \textbf{0.964} & \textbf{0.962}$\pm$0.007 & \textbf{0.841} & \textbf{0.786} & 0.918 & \textbf{0.846}$\pm$0.019 & \textbf{0.913} & \textbf{0.903} & \textbf{0.918} & \textbf{0.910}$\pm$0.011 \\
\hline\hline
\end{tabular}
\end{table*}

%% file: tables/table_persistent_replay.tex
\begin{table}[!t]
\centering
\setlength{\tabcolsep}{3pt}
\providecommand{\ms}[2]{\begin{tabular}[c]{@{}c@{}}#1\\[-1pt]{\scriptsize$\pm$#2}\end{tabular}}
\caption{Detection results under persistent replay attacks of duration $D$. Average over the six source--target pairs; mean over 10 seeds, with the standard deviation of the six-pair average over the 10 seeds below each mean. For each duration, the best value in each column is in bold (the lowest for FPR).}
\label{tab:persistent_replay}
\footnotesize
\begin{tabular}{c|l|ccccc}
\hline\hline
$D$ & Method & Acc & Prec & Rec & F1 & FPR \\
\hline
 & GRU & \ms{0.584}{0.005} & \ms{0.544}{0.004} & \ms{0.890}{0.007} & \ms{0.674}{0.003} & \ms{0.703}{0.012} \\
 & LSTM & \ms{0.586}{0.006} & \ms{0.545}{0.004} & \ms{0.888}{0.009} & \ms{0.675}{0.004} & \ms{0.699}{0.012} \\
10 & 1D-CNN & \ms{0.597}{0.007} & \ms{0.550}{0.004} & \ms{0.938}{0.015} & \ms{0.692}{0.007} & \ms{0.724}{0.009} \\
 & DANN & \ms{0.664}{0.008} & \ms{0.651}{0.009} & \ms{0.666}{0.011} & \ms{0.657}{0.008} & \ms{0.338}{0.013} \\
 & \textbf{TA-UAV (Ours)} & \ms{\textbf{0.947}}{0.011} & \ms{\textbf{0.949}}{0.013} & \ms{\textbf{0.942}}{0.014} & \ms{\textbf{0.945}}{0.012} & \ms{\textbf{0.049}}{0.012} \\
\hline
 & GRU & \ms{0.578}{0.005} & \ms{0.543}{0.004} & \ms{0.881}{0.008} & \ms{0.671}{0.003} & \ms{0.711}{0.013} \\
 & LSTM & \ms{0.579}{0.005} & \ms{0.544}{0.003} & \ms{0.877}{0.010} & \ms{0.670}{0.004} & \ms{0.706}{0.011} \\
15 & 1D-CNN & \ms{0.606}{0.007} & \ms{0.558}{0.004} & \ms{\textbf{0.944}}{0.013} & \ms{0.701}{0.006} & \ms{0.716}{0.009} \\
 & DANN & \ms{0.661}{0.007} & \ms{0.656}{0.007} & \ms{0.649}{0.011} & \ms{0.651}{0.007} & \ms{0.326}{0.011} \\
 & \textbf{TA-UAV (Ours)} & \ms{\textbf{0.932}}{0.011} & \ms{\textbf{0.948}}{0.012} & \ms{0.910}{0.015} & \ms{\textbf{0.928}}{0.012} & \ms{\textbf{0.048}}{0.012} \\
\hline
 & GRU & \ms{0.573}{0.006} & \ms{0.536}{0.004} & \ms{0.887}{0.009} & \ms{0.667}{0.004} & \ms{0.718}{0.012} \\
 & LSTM & \ms{0.572}{0.004} & \ms{0.535}{0.003} & \ms{0.883}{0.010} & \ms{0.665}{0.004} & \ms{0.716}{0.010} \\
20 & 1D-CNN & \ms{0.603}{0.007} & \ms{0.552}{0.004} & \ms{\textbf{0.945}}{0.013} & \ms{0.696}{0.007} & \ms{0.714}{0.009} \\
 & DANN & \ms{0.661}{0.006} & \ms{0.650}{0.007} & \ms{0.645}{0.011} & \ms{0.647}{0.008} & \ms{0.325}{0.009} \\
 & \textbf{TA-UAV (Ours)} & \ms{\textbf{0.923}}{0.010} & \ms{\textbf{0.944}}{0.009} & \ms{0.892}{0.017} & \ms{\textbf{0.916}}{0.012} & \ms{\textbf{0.048}}{0.009} \\
\hline\hline
\end{tabular}
\end{table}

%% file: tables/table_ablation.tex
\begin{table*}[!t]
\centering
\setlength{\tabcolsep}{3.5pt}
\caption{Detection results of different feature-level DA methods with and without the learnable alignment matrix under each attack. Average over the six source--target pairs; mean over 10 seeds, with F1 as mean $\pm$ standard deviation.}
\label{tab:ablation}
\footnotesize
\begin{tabular}{l|cccc|cccc|cccc}
\hline\hline
\multirow{2}{*}{Method} & \multicolumn{4}{c|}{Random attack} & \multicolumn{4}{c|}{Replay attack} & \multicolumn{4}{c}{Stealth attack} \\
\cline{2-13}
 & Acc & Prec & Rec & F1 & Acc & Prec & Rec & F1 & Acc & Prec & Rec & F1 \\
\hline
CORAL & 0.641 & 0.589 & 0.961 & 0.727$\pm$0.010 & 0.598 & 0.554 & 0.890 & 0.681$\pm$0.007 & 0.580 & 0.543 & 0.870 & 0.667$\pm$0.007 \\
CORAL + alignment matrix & \textbf{0.870} & \textbf{0.841} & \textbf{0.967} & \textbf{0.893}$\pm$0.008 & \textbf{0.962} & \textbf{0.953} & \textbf{0.972} & \textbf{0.962}$\pm$0.034 & \textbf{0.887} & \textbf{0.881} & \textbf{0.888} & \textbf{0.883}$\pm$0.008 \\
\hline
MMD & 0.832 & 0.789 & 0.914 & 0.845$\pm$0.005 & 0.620 & 0.600 & 0.658 & 0.626$\pm$0.008 & 0.716 & 0.720 & 0.671 & 0.692$\pm$0.014 \\
MMD + alignment matrix & \textbf{0.909} & \textbf{0.881} & \textbf{0.956} & \textbf{0.915}$\pm$0.006 & \textbf{0.935} & \textbf{0.933} & \textbf{0.936} & \textbf{0.933}$\pm$0.021 & \textbf{0.878} & \textbf{0.897} & \textbf{0.847} & \textbf{0.868}$\pm$0.014 \\
\hline
JAN & 0.832 & 0.791 & 0.911 & 0.845$\pm$0.006 & 0.622 & 0.602 & 0.653 & 0.625$\pm$0.009 & 0.714 & 0.721 & 0.661 & 0.688$\pm$0.012 \\
JAN + alignment matrix & \textbf{0.911} & \textbf{0.883} & \textbf{0.955} & \textbf{0.916}$\pm$0.007 & \textbf{0.937} & \textbf{0.936} & \textbf{0.936} & \textbf{0.934}$\pm$0.022 & \textbf{0.877} & \textbf{0.899} & \textbf{0.842} & \textbf{0.866}$\pm$0.013 \\
\hline\hline
\end{tabular}
\end{table*}

%% file: references.bib
@inproceedings{li2025catch,
title={CATCH: A Modular Cross-domain Adaptive Template with Hook},
author={Li, Xinjin and Lu, Yulie and Cao, Jinghan and Ma, Yu and Li, Zhenglin and Zhou, Yeyang},
booktitle={International Symposium on Visual Computing},
pages={41--52},
year={2025},
organization={Springer}
}

@techreport{euspa2024market,
  author      = {{European Union Agency for the Space Programme (EUSPA)}},
  title       = {{EUSPA EO and GNSS Market Report}},
  institution = {{European Union Agency for the Space Programme}},
  year        = {2024},
  address     = {Luxembourg},
  doi         = {10.2878/73092},
  isbn        = {978-92-9206-079-4}
}

@article{ahmed2025evolution,
  title={Evolution of GNSS/GPS technology and its applications from ancient times to the present},
  author={Ahmed, Wasiu Akande and Isiaka, Lukman Alage and Mala, Baba and Olatoyinbo, Seyi Festus},
  journal={Next Research},
  volume={2},
  number={3},
  pages={100387},
  year={2025},
  publisher={Elsevier}
}

@article{jiang2026uav,
  title={UAV Positioning Using GNSS: A Review of the Current Status},
  author={Jiang, Chaopei and Zhou, Xingyu and Chen, Hua and Liu, Tianjun},
  journal={Drones},
  volume={10},
  number={2},
  pages={91},
  year={2026},
  publisher={MDPI}
}

@article{ranyal2021unmanned,
  title={Unmanned aerial vehicle’s vulnerability to GPS spoofing a review},
  author={Ranyal, Eshta and Jain, Kamal},
  journal={Journal of the Indian Society of Remote Sensing},
  volume={49},
  number={3},
  pages={585--591},
  year={2021},
  publisher={Springer}
}

@article{wesson2012practical,
  title={Practical cryptographic civil GPS signal authentication},
  author={Wesson, Kyle and Rothlisberger, Mark and Humphreys, Todd},
  journal={NAVIGATION: Journal of the Institute of Navigation},
  volume={59},
  number={3},
  pages={177--193},
  year={2012},
  publisher={Wiley Online Library}
}

@article{wei2022perdet,
  title={PerDet: Machine-learning-based UAV GPS spoofing detection using perception data},
  author={Wei, Xiaomin and Wang, Yao and Sun, Cong},
  journal={Remote Sensing},
  volume={14},
  number={19},
  pages={4925},
  year={2022},
  publisher={MDPI}
}

@inproceedings{xue2020deepsim,
  title={Deepsim: Gps spoofing detection on uavs using satellite imagery matching},
  author={Xue, Nian and Niu, Liang and Hong, Xianbin and Li, Zhen and Hoffaeller, Larissa and P{\"o}pper, Christina},
  booktitle={Proceedings of the 36th Annual Computer Security Applications Conference},
  pages={304--319},
  year={2020}
}

@article{hu2025reinforcement,
  title={Reinforcement learning driven integrated detection and mitigation of uav gps spoofing attacks},
  author={Hu, Jueming and Ammar, Mohammad and Hussain, Bilal Zahid and Kim, Jaewon and Khan, Irfan},
  journal={IEEE Internet of Things Journal},
  volume={12},
  number={18},
  pages={36926--36941},
  year={2025},
  doi={10.1109/JIOT.2025.3579307},
  publisher={IEEE}
}

@inproceedings{jansen2018crowd,
  title={Crowd-GPS-Sec: Leveraging crowdsourcing to detect and localize GPS spoofing attacks},
  author={Jansen, Kai and Sch{\"a}fer, Matthias and Moser, Daniel and Lenders, Vincent and P{\"o}pper, Christina and Schmitt, Jens},
  booktitle={2018 IEEE Symposium on Security and Privacy (SP)},
  pages={1018--1031},
  year={2018},
  organization={IEEE}
}

@inproceedings{khoei2022comparative,
  title={A comparative analysis of supervised and unsupervised models for detecting gps spoofing attack on uavs},
  author={Khoei, T Talaei and Gasimova, Aydan and Ahajjam, Mohammad Aymane and Al Shamaileh, Khair and Devabhaktuni, V and Kaabouch, Naima},
  booktitle={2022 IEEE international conference on electro information technology (eIT)},
  pages={279--284},
  year={2022},
  organization={IEEE}
}

@article{varshosaz2019spoofing,
  title={Spoofing detection of civilian UAVs using visual odometry},
  author={Varshosaz, Masood and Afary, Alireza and Mojaradi, Barat and Saadatseresht, Mohammad and Ghanbari Parmehr, Ebadat},
  journal={ISPRS International Journal of Geo-Information},
  volume={9},
  number={1},
  pages={6},
  year={2019},
  publisher={MDPI}
}

@inproceedings{pozzobon2010anti,
  title={Anti-spoofing and open GNSS signal authentication with signal authentication sequences},
  author={Pozzobon, Oscar and Canzian, Luca and Danieletto, Matteo and Dalla Chiara, Andrea},
  booktitle={2010 5th ESA Workshop on Satellite Navigation Technologies and European Workshop on GNSS Signals and Signal Processing (NAVITEC)},
  pages={1--6},
  year={2010},
  organization={IEEE}
}

@inproceedings{montgomery2009receiver,
  title={Receiver-autonomous spoofing detection: Experimental results of a multi-antenna receiver defense against a portable civil GPS spoofer},
  author={Montgomery, Paul Y and Humphreys, Todd E and Ledvina, Brent M},
  booktitle={Proceedings of the 2009 international technical meeting of the institute of navigation},
  pages={124--130},
  year={2009}
}

@techreport{oconnor2019gps,
  author      = {O'Connor, Alan C. and Gallaher, Michael P. and Clark-Sutton, Kyle and Lapidus, Daniel and Oliver, Zack T. and Scott, Troy J. and Wood, Dallas W. and Gonzalez, Manuel A. and Brown, Elizabeth G. and Fletcher, Joshua},
  title       = {Economic Benefits of the Global Positioning System (GPS)},
  institution = {RTI International},
  year        = {2019},
  month       = jun,
  note        = {Sponsored by the National Institute of Standards and Technology}
}

@article{radovs2024recent,
  title={Recent advances on jamming and spoofing detection in GNSS},
  author={Rado{\v{s}}, Katarina and Brki{\'c}, Marta and Begu{\v{s}}i{\'c}, Dinko},
  journal={Sensors},
  volume={24},
  number={13},
  pages={4210},
  year={2024},
  publisher={MDPI}
}

@article{sung2022gps,
  title={GPS spoofing detection method for small UAVs using 1D convolution neural network},
  author={Sung, Young-Hwa and Park, Soo-Jae and Kim, Dong-Yeon and Kim, Sungho},
  journal={Sensors},
  volume={22},
  number={23},
  pages={9412},
  year={2022},
  publisher={MDPI}
}

@article{jafarnia2012gps,
  title={GPS vulnerability to spoofing threats and a review of antispoofing techniques},
  author={Jafarnia-Jahromi, Ali and Broumandan, Ali and Nielsen, John and Lachapelle, G{\'e}rard},
  journal={International Journal of Navigation and Observation},
  volume={2012},
  number={1},
  pages={127072},
  year={2012},
  publisher={Wiley Online Library}
}

@inproceedings{aissou2021tree,
  title={Tree-based supervised machine learning models for detecting GPS spoofing attacks on UAS},
  author={Aissou, Ghilas and Slimane, Hadjar Ould and Benouadah, Selma and Kaabouch, Naima},
  booktitle={2021 IEEE 12th Annual Ubiquitous Computing, Electronics \& Mobile Communication Conference (UEMCON)},
  pages={0649--0653},
  year={2021},
  organization={IEEE}
}

@inproceedings{khoei2023supervised,
  title={Supervised deep learning models for detecting GPS spoofing attacks on unmanned aerial vehicles},
  author={Khoei, Tala Talaei and Aissou, Ghilas and Al Shamaileh, Khair and Devabhaktuni, Vijaya Kumar and Kaabouch, Naima},
  booktitle={2023 IEEE international conference on electro information technology (eIT)},
  pages={340--346},
  year={2023},
  organization={IEEE}
}

@inproceedings{semanjski2019use,
  title={Use and validation of supervised machine learning approach for detection of GNSS signal spoofing},
  author={Semanjski, Silvio and Muls, Alain and Semanjski, Ivana and De Wilde, Wim},
  booktitle={2019 international conference on localization and GNSS (ICL-GNSS)},
  pages={1--6},
  year={2019},
  organization={IEEE}
}

@article{kerns2014unmanned,
  author    = {Kerns, Andrew J. and Shepard, Daniel P. and Bhatti, Jahshan A. and Humphreys, Todd E.},
  title     = {Unmanned Aircraft Capture and Control Via {GPS} Spoofing},
  journal   = {Journal of Field Robotics},
  volume    = {31},
  number    = {4},
  pages     = {617--636},
  year      = {2014},
  publisher = {Wiley Online Library}
}

@inproceedings{tippenhauer2011requirements,
  author    = {Tippenhauer, Nils Ole and P{\"{o}}pper, Christina and Rasmussen, Kasper Bonne and Capkun, Srdjan},
  title     = {On the Requirements for Successful {GPS} Spoofing Attacks},
  booktitle = {Proceedings of the 18th ACM Conference on Computer and Communications Security (CCS)},
  pages     = {75--86},
  year      = {2011},
  publisher = {ACM},
  address   = {New York, NY, USA}
}

@article{shafiee2018detection,
  author    = {Shafiee, Ehsan and Mosavi, Mohammad Reza and Moazedi, Mehdi},
  title     = {Detection of Spoofing Attack Using Machine Learning Based on Multi-Layer Neural Network in Single-Frequency {GPS} Receivers},
  journal   = {Journal of Navigation},
  volume    = {71},
  number    = {1},
  pages     = {169--188},
  year      = {2018},
  publisher = {Cambridge University Press}
}

@inproceedings{ranganathan2016spree,
  author    = {Ranganathan, Aanjhan and {\'O}lafsd{\'o}ttir, Hildur and Capkun, Srdjan},
  title     = {{SPREE}: A Spoofing Resistant {GPS} Receiver},
  booktitle = {Proceedings of the 22nd Annual International Conference on Mobile Computing and Networking (MobiCom)},
  pages     = {348--360},
  year      = {2016},
  publisher = {ACM},
  address   = {New York, NY, USA}
}

@article{shukla2024trajectory,
  title={Trajectory-prediction techniques for unmanned aerial vehicles (UAVs): A comprehensive survey},
  author={Shukla, Pushpak and Shukla, Shailendra and Singh, Amit Kumar},
  journal={IEEE Communications Surveys \& Tutorials},
  volume={27},
  number={3},
  pages={1867--1910},
  year={2025},
  publisher={IEEE}
}

@article{hochreiter1997long,
  author    = {Hochreiter, Sepp and Schmidhuber, J{\"u}rgen},
  title     = {Long Short-Term Memory},
  journal   = {Neural Computation},
  volume    = {9},
  number    = {8},
  pages     = {1735--1780},
  year      = {1997},
  publisher = {MIT Press}
}

@inproceedings{cho2014learning,
  author    = {Cho, Kyunghyun and van Merrienboer, Bart and G{\"u}l{\c{c}}ehre, {\c{C}}a\u{g}lar and Bahdanau, Dzmitry and Bougares, Fethi and Schwenk, Holger and Bengio, Yoshua},
  title     = {Learning Phrase Representations using {RNN} Encoder-Decoder for Statistical Machine Translation},
  booktitle = {Proceedings of the 2014 Conference on Empirical Methods in Natural Language Processing (EMNLP)},
  pages     = {1724--1734},
  year      = {2014},
  publisher = {Association for Computational Linguistics}
}

@article{lu2024uav,
  author    = {Lu, Hui and Wang, Zan and Shi, Yuhui},
  title     = {Unmanned Aerial Vehicle Flight Data Anomaly Detection Based on Multirate-Aware {LSTM}},
  journal   = {IEEE Transactions on Instrumentation and Measurement},
  volume    = {73},
  pages     = {1--13},
  year      = {2024},
  publisher = {IEEE},
  doi       = {10.1109/TIM.2024.3440379}
}

@article{tang2023gru,
  author    = {Tang, Chaofan and Xu, Lijuan and Yang, Bo and Tang, Yongwei and Zhao, Dawei},
  title     = {{GRU}-Based Interpretable Multivariate Time Series Anomaly Detection in Industrial Control System},
  journal   = {Computers \& Security},
  volume    = {127},
  pages     = {103094},
  year      = {2023},
  publisher = {Elsevier}
}

@article{pan2010survey,
  author    = {Pan, Sinno Jialin and Yang, Qiang},
  title     = {A Survey on Transfer Learning},
  journal   = {IEEE Transactions on Knowledge and Data Engineering},
  volume    = {22},
  number    = {10},
  pages     = {1345--1359},
  year      = {2010},
  publisher = {IEEE}
}

@article{ben2010theory,
  author    = {Ben-David, Shai and Blitzer, John and Crammer, Koby and Kulesza, Alex and Pereira, Fernando and Vaughan, Jennifer Wortman},
  title     = {A Theory of Learning from Different Domains},
  journal   = {Machine Learning},
  volume    = {79},
  number    = {1--2},
  pages     = {151--175},
  year      = {2010},
  publisher = {Springer}
}

@article{wang2018deep,
  author    = {Wang, Mei and Deng, Weihong},
  title     = {Deep Visual Domain Adaptation: A Survey},
  journal   = {Neurocomputing},
  volume    = {312},
  pages     = {135--153},
  year      = {2018},
  publisher = {Elsevier}
}

@inproceedings{sun2016deep,
  author    = {Sun, Baochen and Saenko, Kate},
  title     = {Deep {CORAL}: Correlation Alignment for Deep Domain Adaptation},
  booktitle = {Proceedings of the European Conference on Computer Vision (ECCV) Workshops},
  pages     = {443--450},
  year      = {2016},
  publisher = {Springer},
  address   = {Cham}
}

@article{ganin2016domain,
  author    = {Ganin, Yaroslav and Ustinova, Evgeniya and Ajakan, Hana and Germain, Pascal and Larochelle, Hugo and Laviolette, Fran{\c{c}}ois and Marchand, Mario and Lempitsky, Victor},
  title     = {Domain-Adversarial Training of Neural Networks},
  journal   = {Journal of Machine Learning Research},
  volume    = {17},
  number    = {59},
  pages     = {1--35},
  year      = {2016}
}

@article{guo2019deep,
  author    = {Guo, Liang and Lei, Yaguo and Xing, Shanshan and Yan, Tao and Li, Naipeng},
  title     = {Deep Convolutional Transfer Learning Network: A New Method for Intelligent Fault Diagnosis of Machines With Unlabeled Data},
  journal   = {IEEE Transactions on Industrial Electronics},
  volume    = {66},
  number    = {9},
  pages     = {7316--7325},
  year      = {2019},
  publisher = {IEEE}
}

@article{wang2019adversarial,
  author    = {Wang, Jindong and Chen, Yiqiang and Feng, Wenjie and Yu, Han and Huang, Meiyu and Yang, Qiang},
  title     = {Transfer Learning with Dynamic Distribution Adaptation},
  journal   = {ACM Transactions on Intelligent Systems and Technology},
  volume    = {11},
  number    = {1},
  pages     = {1--25},
  year      = {2020},
  publisher = {ACM}
}

@inproceedings{cai2021time,
  title={Time series domain adaptation via sparse associative structure alignment},
  author={Cai, Ruichu and Chen, Jiawei and Li, Zijian and Chen, Wei and Zhang, Keli and Ye, Junjian and Li, Zhuozhang and Yang, Xiaoyan and Zhang, Zhenjie},
  booktitle={Proceedings of the AAAI conference on artificial intelligence},
  volume={35},
  number={8},
  pages={6859--6867},
  year={2021}
}

@article{zhou2022domain,
  title={Domain generalization: A survey},
  author={Zhou, Kaiyang and Liu, Ziwei and Qiao, Yu and Xiang, Tao and Loy, Chen Change},
  journal={IEEE transactions on pattern analysis and machine intelligence},
  volume={45},
  number={4},
  pages={4396--4415},
  year={2023},
  publisher={IEEE}
}

@article{collegio2026uav,
  title={UAV-based Unsupervised Domain Adaptation for Road Extraction},
  author={Collegio, Gustavo Rota and Guimar{\~a}es Filho, Antonio Gaudencio and Dal Poz, Aluir Porf{\'\i}rio and Habib, Ayman},
  journal={ISPRS Annals of the Photogrammetry, Remote Sensing and Spatial Information Sciences},
  volume={X-3/W4-2025},
  pages={79--84},
  year={2026},
  publisher={Copernicus Publications G{\"o}ttingen, Germany}
}

@article{kouw2018introduction,
  title={An introduction to domain adaptation and transfer learning},
  author={Kouw, Wouter M and Loog, Marco},
  journal={arXiv preprint arXiv:1812.11806},
  year={2018}
}

@article{zhang2022transfer,
  title={Transfer adaptation learning: A decade survey},
  author={Zhang, Lei and Gao, Xinbo},
  journal={IEEE Transactions on Neural Networks and Learning Systems},
  volume={35},
  number={1},
  pages={23--44},
  year={2024},
  publisher={IEEE}
}

@article{he2025unsupervised,
  title={Unsupervised Cross-Domain Attack Traffic Classifier for Intelligent Connected Vehicle},
  author={He, Yongping and Xia, Yuanqing and Yan, Tijin and Zhan, Yufeng and Song, Jiaru and Feng, Zihang},
  journal={IEEE Transactions on Industrial Electronics},
  volume={73},
  number={2},
  pages={3025--3036},
  year={2026},
  publisher={IEEE}
}

@incollection{tsantekidis2022recurrent,
  title={Recurrent neural networks},
  author={Tsantekidis, Avraam and Passalis, Nikolaos and Tefas, Anastasios},
  booktitle={Deep learning for robot perception and cognition},
  pages={101--115},
  year={2022},
  publisher={Elsevier}
}

@inproceedings{chung2015gated,
  title={Gated feedback recurrent neural networks},
  author={Chung, Junyoung and Gulcehre, Caglar and Cho, Kyunghyun and Bengio, Yoshua},
  booktitle={International conference on machine learning},
  pages={2067--2075},
  year={2015},
  organization={PMLR}
}

@article{encalada2022early,
  title={Early fault detection in the main bearing of wind turbines based on gated recurrent unit (GRU) neural networks and SCADA data},
  author={Encalada-D{\'a}vila, {\'A}ngel and Moy{\'o}n, Luis and Tutiven, Christian and Puruncajas, Bryan and Vidal, Yolanda},
  journal={IEEE/ASME Transactions On Mechatronics},
  volume={27},
  number={6},
  pages={5583--5593},
  year={2022},
  publisher={IEEE}
}

@article{hu2024reinforcement,
  title={Reinforcement learning with predefined and inferred reward machines in stochastic games},
  author={Hu, Jueming and Paliwal, Yash and Kim, Hyohun and Wang, Yanze and Xu, Zhe},
  journal={Neurocomputing},
  volume={599},
  pages={128170},
  year={2024},
  publisher={Elsevier}
}

@inproceedings{momit2026deep,
  title={Deep Q-Network With Lagrangian Relaxation for Autonomous Aircraft Landing},
  author={Momit, Musabbir Al and Jiang, Wen and Hussain, Bilal Zahid and Ammar, Mohammad and Bhujel, Sajan and Pang, Yutian and Khan, Irfan and Lei, Tingjun and Hu, Jueming},
  booktitle={AIAA SCITECH 2026 Forum},
  pages={1983},
  year={2026}
}

@inproceedings{devanga2025deep,
  title={Deep Reinforcement Learning for USV Navigation in Dynamic Ocean Environments},
  author={Devanga, Ashwin and Lei, Tingjun and Hu, Jueming and Luo, Chaomin and Shao, Sicong},
  booktitle={2025 IEEE International Conference on Robotics and Biomimetics (ROBIO)},
  pages={1024--1029},
  year={2025},
  organization={IEEE}
}

@inproceedings{zhao2010convex,
  title={From convex to nonconvex: a loss function analysis for binary classification},
  author={Zhao, Lei and Mammadov, Musa and Yearwood, John},
  booktitle={2010 IEEE international conference on data mining workshops},
  pages={1281--1288},
  year={2010},
  organization={IEEE}
}

@article{nguyen2021domain,
  title={Domain invariant representation learning with domain density transformations},
  author={Nguyen, A Tuan and Tran, Toan and Gal, Yarin and Baydin, Atilim Gunes},
  journal={Advances in neural information processing systems},
  volume={34},
  pages={5264--5275},
  year={2021}
}

@inproceedings{osumi2019domain,
  title={Domain adaptation using a gradient reversal layer with instance weighting},
  author={Osumi, Kosuke and Yamashita, Takayoshi and Fujiyoshi, Hironobu},
  booktitle={2019 16th International Conference on Machine Vision Applications (MVA)},
  pages={1--5},
  year={2019},
  organization={IEEE}
}

@article{van2008visualizing,
  title={Visualizing data using t-SNE.},
  author={Van der Maaten, Laurens and Hinton, Geoffrey},
  journal={Journal of machine learning research},
  volume={9},
  number={11},
  pages={2579--2605},
  year={2008}
}

@incollection{villani2009wasserstein,
  title={The wasserstein distances},
  author={Villani, C{\'e}dric},
  booktitle={Optimal transport: old and new},
  pages={93--111},
  year={2009},
  publisher={Springer}
}

@article{gretton2012kernel,
  title={A Kernel Two-Sample Test},
  author={Gretton, Arthur and Borgwardt, Karsten M. and Rasch, Malte J. and Sch{\"o}lkopf, Bernhard and Smola, Alexander},
  journal={Journal of Machine Learning Research},
  volume={13},
  number={25},
  pages={723--773},
  year={2012}
}

@inproceedings{long2015learning,
  title={Learning Transferable Features with Deep Adaptation Networks},
  author={Long, Mingsheng and Cao, Yue and Wang, Jianmin and Jordan, Michael I.},
  booktitle={Proceedings of the 32nd International Conference on Machine Learning (ICML)},
  pages={97--105},
  year={2015}
}

@inproceedings{long2017deep,
  title={Deep Transfer Learning with Joint Adaptation Networks},
  author={Long, Mingsheng and Zhu, Han and Wang, Jianmin and Jordan, Michael I.},
  booktitle={Proceedings of the 34th International Conference on Machine Learning (ICML)},
  pages={2208--2217},
  year={2017}
}
